\documentclass[aps,prx,twocolumn,longbibliography,amsmath,amssymb,floatfix]{revtex4-2}
\usepackage{graphicx,bm,xcolor}
\usepackage{enumitem}
\setlist{itemsep=1pt,parsep=0pt,topsep=3pt,partopsep=0pt}
\setlist[itemize]{leftmargin=1.2em}
\usepackage[colorlinks=true,linkcolor=blue!50!black,citecolor=blue!50!black,urlcolor=blue!50!black]{hyperref}

\newcommand{\up}{{\uparrow}}
\newcommand{\dn}{{\downarrow}}
\newcommand{\rhoeta}{\rho_\eta}

\begin{document}

\title{Vortex fractionalization in altermagnetic superconductors}
\author{Marcel Franz}
\affiliation{Department of Physics and Astronomy, and Quantum Matter Institute, University of British Columbia, Vancouver, BC, Canada V6T 1Z1}
\date{\today}
\begin{abstract}
Half-quantum vortices are fractional topological defects of multicomponent superconductors, but in bulk they are typically energetically disfavored relative to conventional vortices. We show that altermagnetic electronic structure provides an intrinsic mechanism for vortex fractionalization, making half-quantum vortices thermodynamically stable over a substantial portion of the magnetic phase diagram of spin-triplet altermagnetic superconductors. In the nonrelativistic limit, a $d$-wave altermagnet supports two equal-spin triplet condensates that cannot be phase-locked. Orthogonal anisotropies of the two condensates geometrically frustrate a common vortex lattice, while spin fluctuations generate an intercomponent Andreev--Bashkin drag. Ginzburg--Landau theory with microscopically derived coefficients shows that these effects stabilize split half-quantum-vortex lattices near $H_{c2}$ in strongly type-II bulk materials and at millitesla fields in thin films, including incommensurate lattices and stripe crystals. The sign of the drag is controlled by Fermi-surface topology: closed Fermi surfaces favor separated half-quantum vortices, whereas open Fermi surfaces bind them into composite vortices. The same Lifshitz transition changes the Chern number of each condensate from $\pm1$ to 0, so the regime in which drag favors separated half-quantum vortices is also the regime in which an isolated half-quantum vortex binds a Majorana zero mode. The resulting phases have distinctive signatures in scanning tunneling microscopy, scanning magnetometry, and small-angle neutron scattering, including vortex-core shapes whose orientation reveals their spin.
\end{abstract}

\maketitle

\section{Introduction}

\begin{figure*}[tp]
\includegraphics[width=0.95\textwidth]{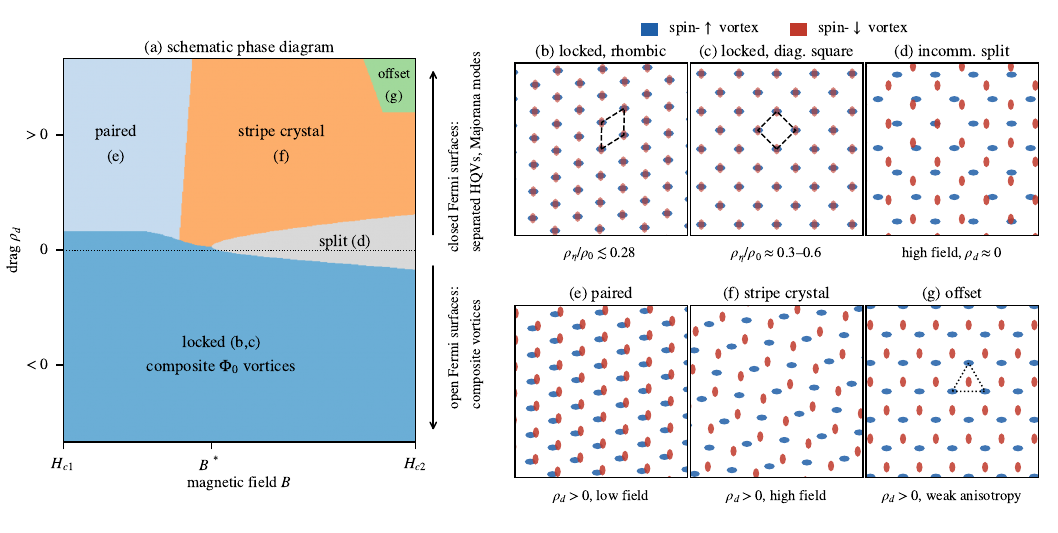}
\caption{Overview. (a)~Schematic phase diagram showing the evolution from composite vortices to fractionalized and ordered HQV matter as magnetic field $B$ and intercomponent drag $\rho_d$ are varied, based on the London (Fig.~\ref{fig:bulkphase}), lowest-Landau-level (Fig.~\ref{fig:hc2}) and thin-film (Fig.~\ref{fig:phase}) calculations. Negative drag, realized for open Fermi surfaces, locks the two spin sublattices into composite $\Phi_0$ vortices. Near $\rho_d=0$, geometric frustration splits them above $B^*$ into incommensurate HQV lattices. Positive drag, realized for closed Fermi surfaces, separates them into displaced pairs and ordered HQV crystals; in this regime an isolated HQV also binds a Majorana zero mode. In films $B^*$ is lower by orders of magnitude. (b,c)~Composite vortices form locked rhombic or diagonal-square lattices. (d,e)~Fractionalized HQVs form incommensurate split or displaced-pair lattices. (f,g)~Ordered HQV matter includes stripe and offset crystals. Spin-up (blue) and spin-down (red) cores are elongated along perpendicular crystal axes; dashed lines in (b,c) mark unit cells.}
\label{fig:sketch}
\end{figure*}

Half-quantum vortices (HQVs) are the generic fractional topological defects of multicomponent order parameters~\cite{Volovik1976,Mermin1979,Salomaa1987,Volovik2009}. Carrying magnetic flux $\Phi_0/2=hc/4e$ in a superconductor, they are fractionalized vortices in which only one component of the order parameter winds. They were first predicted for superfluid $^3$He-A~\cite{Volovik1976} and for unconventional superconductors~\cite{Barone1987}, and have since been observed in the polar phase of superfluid $^3$He~\cite{Autti2016,Makinen2019}, in exciton-polariton condensates~\cite{Lagoudakis2009} and in spinor Bose--Einstein condensates~\cite{Seo2015}. Related fractional vortices occur in multiband superconductors~\cite{Tanaka2001,Babaev2002,Babaev2017}. HQVs are distinct from the half flux quanta trapped at $\pi$ junctions of $d$-wave superconductors~\cite{Tsuei2000}, which are set by sign-changing property of the order parameter and the junction geometry rather than by a multicomponent order parameter.

In bulk superconductors, however, HQVs are energetically disfavored. An isolated HQV carries an unscreened spin supercurrent, so its energy diverges logarithmically with system size~\cite{Babaev2002,Chung2007}, and two HQVs of opposite spin bind into a conventional $\Phi_0$ vortex. In superconductors HQVs have been stabilized in mesoscopic samples~\cite{Chung2007,Jang2011}, and vortices carrying a fraction of the flux quantum have recently been imaged in a multiband iron-based superconductor~\cite{Iguchi2023}. In dense vortex lattices the logarithmic penalty is cut off by the vortex spacing. Chung, Agterberg and Kim (CAK)~\cite{Chung2009} showed that near $H_{c2}$ of a spin-triplet superconductor lattices of HQVs can become favorable, provided the spin superfluid stiffness is sufficiently reduced below the charge stiffness. Related interlaced lattices occur in rotating two-component Bose--Einstein condensates~\cite{Mueller2002,Kasamatsu2003,Schweikhard2004,Kasamatsu2005}. In all these systems, however, the condition for HQV stability depends on a phenomenological coupling whose value and even sign are generally unknown. HQVs are also of interest beyond their energetics: in an equal-spin-triplet chiral $p$-wave condensate with odd Chern number, each HQV binds a single unpaired Majorana zero mode~\cite{Read2000,Ivanov2001}, making HQV matter a potential platform for non-Abelian physics~\cite{Alicea2012,Franz2015}.

In this paper we show that altermagnetic electronic structure provides an intrinsic route to vortex fractionalization: conventional $\Phi_0$ vortices split into thermodynamically stable HQVs over a substantial portion of the magnetic phase diagram. Here, by contrast, the relevant interactions follow from the spin-split electronic structure itself. Altermagnets are collinear compensated magnets whose electronic bands are spin split in momentum space, with a $d$-, $g$- or $i$-wave pattern dictated by crystal symmetry even in the absence of spin--orbit coupling (SOC)~\cite{Smejkal2022a,Smejkal2022b}. When an altermagnetic metal becomes superconducting, the spin splitting strongly suppresses conventional spin-singlet pairing. The leading instability is then an equal-spin-pairing (ESP) triplet state, in which spin-up and spin-down electrons condense separately~\cite{Brekke2023,Zhu2023,Carvalho2024,Heung2024,Chakraborty2025,Leraand2025,Monkman2026,Fradkin2026,Franz2026}. 

In the nonrelativistic limit the two condensates cannot be phase-locked: they interact only through the electromagnetic field and through their currents. This makes superconducting altermagnets hosts for persistent pure spin supercurrents~\cite{Monkman2026} and allows two complementary consequences of the spin-split bands---geometric frustration and intercomponent drag---to drive vortex fractionalization.

\begin{figure}[tbp]
\includegraphics[width=\columnwidth]{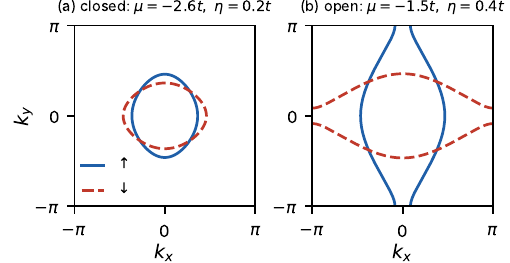}
\caption{Spin-split Fermi surfaces of the $d$-wave altermagnet model, Eq.~(\ref{eq:xi}). (a)~Closed Fermi surfaces at $\mu=-2.6t$, $\eta=0.2t$, the parameters of Ref.~\cite{Monkman2026}. (b)~Open, quasi-one-dimensional Fermi surfaces at $\mu=-1.5t$, $\eta=0.4t$, beyond the Lifshitz point $\mu=-4\eta$.}
\label{fig:fs}
\end{figure}

\emph{Frustration.} The first mechanism is specific to $d$-wave altermagnets. Because the spin-up and spin-down Fermi surfaces are elongated along perpendicular directions [Fig.~\ref{fig:fs}(a)], the two condensates inherit superfluid-stiffness tensors $\hat\rho_{\up,\dn}=\rho_0\openone\pm\rhoeta\tau_z$, with isotropic part $\rho_0$ and anisotropy $\rhoeta$, whose anisotropy axes are rotated by $90^\circ$~\cite{Monkman2026}. Each condensate therefore favors a triangular vortex lattice stretched along a different direction. A lattice of composite vortices must compromise between these incompatible vortex metrics and pays a geometric frustration energy. The magnetostatic energy locking the two spin sublattices together, by contrast, vanishes in the dense-vortex limit. The sublattices therefore unlock at high fields into mutually incommensurate HQV lattices [Fig.~\ref{fig:sketch}(d)], above $B^*\lesssim3\,\Phi_0/\lambda^2$ in strongly type-II bulk materials and at fields of order millitesla in thin films. The frustration vanishes only at the discrete commensurate anisotropies $\rhoeta/\rho_0=1/2,\ \sqrt{4/7},\ \sqrt3/2,\dots$, which follow from an $\mathrm{SL}(2,\mathbb Z)$ condition. This mechanism has no analogue in a single-component anisotropic superconductor, which has only one preferred vortex metric; elliptical vortices in a single-component altermagnetic superconductor were studied in Ref.~\cite{Mazanik2026}.

\emph{Drag.} The second mechanism applies more generally to two-component superconductors. Without SOC, spin fluctuations cannot phase-lock the condensates, but they generate a current--current (Andreev--Bashkin) drag $\rho_d\,\bm v^s_\up\!\cdot\!\bm v^s_\dn$~\cite{Andreev1975}. Positive drag reduces the spin stiffness below the charge stiffness and separates opposite-spin HQVs, whereas negative drag binds them into composite vortices. A drag of only $|\rho_d|\sim10^{-3}\rho_0$ reorganizes the lattice. Microscopically we find that its sign is controlled by Fermi-surface topology: closed spin-split Fermi surfaces give positive drag, while open Fermi surfaces beyond the Lifshitz transition give negative drag. For representative closed Fermi surfaces the microscopic estimate $\rho_d/\rho_0\sim0.01$--$0.03$ exceeds by several times the few-$10^{-3}$ scale that reorganizes the vortex lattice, so fractionalization does not require tuning the drag close to threshold. The same Lifshitz transition changes the Chern number of each spin condensate from $\pm1$ to 0. Thus Fermi-surface topology simultaneously controls whether HQVs bind to one another and whether an isolated HQV carries a Majorana zero mode.

Figure~\ref{fig:sketch} organizes the resulting vortex matter into three classes: locked composite vortices, fractionalized HQVs, and ordered HQV crystals. The generic positive-drag state at high fields is a \emph{stripe crystal} in which spin-up and spin-down vortices occupy alternating rows [Fig.~\ref{fig:sketch}(f)]. It replaces the offset lattice of CAK over most of the phase diagram and appears independently in London lattice sums, free-vortex relaxation in films, lowest-Landau-level theory near $H_{c2}$, and full Ginzburg--Landau simulations, where it forms spontaneously from random initial states.

The fractionalization also has a direct real-space signature. Because the two condensates are anisotropic along perpendicular directions, spin-up and spin-down vortex cores are elliptical with perpendicular long axes. A stripe crystal therefore appears in conventional scanning tunneling microscopy as rows of perpendicular ellipses even without spin resolution. Scanning magnetometry and small-angle neutron scattering provide complementary probes.

The remainder of the paper develops the microscopic theory and follows the resulting vortex matter across the magnetic phase diagram.

\section{Model and Ginzburg--Landau theory}
\label{sec:model}

\subsection{Microscopic model}
\label{sec:micro}

We consider the minimal model of a $d$-wave altermagnetic metal introduced in Ref.~\cite{Smejkal2022a,Smejkal2022b}: a single band on the square lattice (lattice constant set to unity) with Hamiltonian $H=H_0+H_I$. The kinetic term is
\begin{align}
H_0&=\sum_{\bm k}\psi^\dagger_{\bm k}\big[h_0(\bm k)-\mu\big]\psi_{\bm k},\qquad \psi_{\bm k}=(c_{\bm k\up},c_{\bm k\dn})^T,\nonumber\\
h_0(\bm k)&=-2t(\cos k_x+\cos k_y)-2\eta\,\sigma_z(\cos k_x-\cos k_y),
\label{eq:H0}
\end{align}
where $\sigma_z$ is a Pauli matrix in spin space and $\mu$ the chemical potential. The $\eta$ term is the altermagnetic spin splitting. It breaks time-reversal symmetry $\mathcal T$ but preserves the combination $C_{4z}\mathcal T$ of a $90^\circ$ rotation and time reversal, which guarantees zero net magnetization. Because $h_0$ is diagonal in spin, $S_z$ is conserved and the band dispersions are
\begin{equation}
\xi_\sigma(\bm k)=-2(t+\sigma\eta)\cos k_x-2(t-\sigma\eta)\cos k_y-\mu,
\label{eq:xi}
\end{equation}
with $\sigma=\pm1$ for spin $\up,\dn$. Spin-up carriers have the larger hopping, and hence the smaller effective mass, along $x$; spin-down carriers along $y$. The Fermi surfaces of the two spin species are therefore elongated along perpendicular directions  as shown in Fig.~\ref{fig:fs}. They are closed for $\mu<-4\eta$ and open into quasi-one-dimensional sheets for $-4\eta<\mu<4\eta$ when  $\eta>0$.

The interaction is
\begin{equation}
H_I=-V_1\sum_{\langle ij\rangle}n_in_j+U\sum_in_{i\up}n_{i\dn},
\label{eq:HI}
\end{equation}
with $n_i=\sum_\sigma c^\dagger_{i\sigma}c_{i\sigma}$. The nearest-neighbor attraction $V_1>0$ is the pairing interaction of Ref.~\cite{Monkman2026}. The on-site repulsion $U$ does not act in the equal-spin channel and therefore does not affect the mean-field state. Together with the opposite-spin part of $V_1$, however, it couples the two spin species and generates the drag of Sec.~\ref{sec:drag}.

When inversion symmetry is broken, for instance by a substrate, a Rashba term $h_R(\bm k)=2\lambda_R(\sigma_x\sin k_y-\sigma_y\sin k_x)$ is added to $h_0$~\cite{Monkman2026}. It breaks $S_z$ conservation. Unless stated otherwise we work in the nonrelativistic limit $\lambda_R=0$.

Although the above model Hamiltonian defines a two-dimensional altermagnetic superconductor in what follows we will use it interchangeably to model both a thin-film geometry and a 3D bulk. The latter case we view simply as a stack of weakly coupled monolayers. While the physics we study is independent of the exact strength and nature of the interlayer coupling, for the sake of concreteness we envision it to be a weak spin-conserving single-electron tunneling.    

\paragraph{Equal-spin pairing}
Decoupling $H_I$ in the equal-spin channel with bond order parameters $\Delta^\sigma_{ij}=V_1\langle c_{i\sigma}c_{j\sigma}\rangle=e^{i\vartheta_{ij}}\Delta_\sigma$, where $\vartheta_{ij}$ is the angle of bond $ij$, gives
\begin{equation}
\begin{split}
H^\sigma_{\rm MF}={}&\sum_{\bm k}\xi_\sigma(\bm k)c^\dagger_{\bm k\sigma}c_{\bm k\sigma}+\frac{2N}{V_1}|\Delta_\sigma|^2\\
&+\Delta_\sigma\sum_{\bm k}\big(S_{\bm k\sigma}c^\dagger_{\bm k\sigma}c^\dagger_{-\bm k\sigma}+{\rm h.c.}\big),
\end{split}
\label{eq:HMF}
\end{equation}
with $S_{\bm k\sigma}=\sin k_x+ic_\sigma\sin k_y$ and $N$ the number of sites. The quasiparticle energies are $E_{\bm k\sigma}=\pm\big[\xi_\sigma^2+|\Delta_\sigma(\bm k)|^2\big]^{1/2}$, where $\Delta_\sigma(\bm k)\equiv\Delta_\sigma S_{\bm k\sigma}$. The gap amplitude obeys the BCS-type equation $1=(V_1/2N)\sum_{\bm k}|S_{\bm k\sigma}|^2\tanh(E_{\bm k\sigma}/2T)/E_{\bm k\sigma}$. For $\eta\gtrsim\Delta$ this equal-spin chiral $p$-wave state preempts singlet pairing, because the spin splitting is strongly pair breaking for singlets~\cite{Monkman2026}. The four combinations of chiralities $c_\sigma=\pm1$ are degenerate in the nonrelativistic limit. $c_\up=-c_\dn$ gives the helical state $p^\up_-\otimes p^\dn_+$, which Rashba SOC selects, and $c_\up=c_\dn$ the chiral states. Our results do not depend on this choice. The mean-field Hamiltonian is a sum $H^\up_{\rm MF}+H^\dn_{\rm MF}$, so the system consists of two independent condensates, one per spin.

\paragraph{Topology}
Each species is a spinless chiral $p$-wave superconductor on the square lattice. Its gap $\Delta_\sigma(\bm k)$ is odd in $\bm k$ and vanishes at the four time-reversal-invariant momenta $\bm K_i\in\{\Gamma,X,Y,M\}$, so the BdG Chern number is fixed by the signs of $\xi_\sigma$ there ~\cite{Sato2009,Sato2010},
\begin{equation}
C_\sigma=-\frac{c_\sigma}{2}\Big[\mathrm{sgn}\,\xi_\sigma(\Gamma)-\mathrm{sgn}\,\xi_\sigma(X)-\mathrm{sgn}\,\xi_\sigma(Y)+\mathrm{sgn}\,\xi_\sigma(M)\Big].
\label{eq:chern}
\end{equation}
For closed electron-like Fermi surfaces, $-4t<\mu<-4\eta$, only $\Gamma$ is occupied and $|C_\sigma|=1$. At the Lifshitz point $\mu=-4\eta$ the Fermi surface of each species reaches a second time-reversal-invariant momentum ($Y$ for spin up, $X$ for spin down), where the odd-parity gap vanishes. The bulk gap closes and the Chern number changes by one, so the open Fermi surfaces of Fig.~\ref{fig:fs}(b) have $C_\sigma=0$. This does not depend on the form of the gap: for any odd-parity superconductor the parity of the Chern number equals the parity of the number of occupied time-reversal-invariant momenta~\cite{Sato2009,Sato2010}. A vortex with odd winding binds an unpaired Majorana zero mode only if $C_\sigma$ is odd~\cite{Read2000}. Majorana zero modes in HQVs therefore require closed Fermi surfaces. The open-sheet state behaves instead as weakly coupled Kitaev chains with weak topological indices, for which crystal dislocations rather than vortices can bind zero modes~\cite{Teo2010}.

\paragraph{Symmetries}
In the nonrelativistic limit the model has the following symmetries:
\begin{itemize}
\item separate U(1) phase rotations for each spin species, $\mathrm U(1)_\up\times\mathrm U(1)_\dn$;
\item inversion, since $\xi_\sigma(\bm k)=\xi_\sigma(-\bm k)$;
\item the mirrors $k_x\to-k_x$ and $k_y\to-k_y$, which act within each spin species;
\item $C_{4z}\mathcal T$, which maps $\xi_\up(k_x,k_y)\to\xi_\dn(k_y,k_x)$ and so exchanges the two species while rotating the lattice.
\end{itemize}
Each species on its own has only the twofold symmetries $C_{2z}$ and the two mirrors ($C_{2v}$), and lacks the fourfold rotation. This low symmetry is the origin of much that follows.

\subsection{Ginzburg--Landau theory}
\label{sec:GL}

Near $T_c$ we describe the two condensates by complex order parameters $\psi_\sigma\propto\Delta_\sigma$. The symmetries listed above restrict the GL free energy density, to quadratic order in gradients, to the form
\begin{equation}
f=\sum_\sigma\Big[\alpha|\psi_\sigma|^2+\frac{\beta}{2}|\psi_\sigma|^4+\sum_{i=x,y}K_{\sigma,i}|D_i\psi_\sigma|^2\Big]+f_{\rm int}+\frac{B^2}{8\pi},
\label{eq:GL}
\end{equation}
with $\bm D=\nabla-ig\bm A$, $g=2e/\hbar c$ and $\bm B=\nabla\times\bm A$. Specifically:
\begin{itemize}
\item $C_{4z}\mathcal T$ requires $\alpha$ and $\beta$ to be the same for both species.
\item The mirrors make the gradient tensors diagonal.
\item $C_{4z}\mathcal T$ relates the gradient coefficients of the two species,
\begin{equation}
K_{\up,x}=K_{\dn,y}\equiv K_+,\qquad K_{\up,y}=K_{\dn,x}\equiv K_-.
\label{eq:K12}
\end{equation}
\item $f_{\rm int}$ collects the couplings between the condensates (Sec.~\ref{sec:couplings}); it vanishes at the mean-field level.
\end{itemize}
The coefficients follow from the standard Gor'kov expansion of the mean-field free energy (Appendix~\ref{app:glcoef}); $K_\pm$ are Fermi-surface averages of the squared Fermi velocities, so $K_+\neq K_-$ reflects the anisotropic Fermi surface of each species. The GL length scales follow from Eq.~(\ref{eq:GL}). The equilibrium amplitude is $\psi_0^2=-\alpha/\beta$. Each species has an anisotropic coherence length $\xi_{\sigma,i}^2=K_{\sigma,i}/|\alpha|$; we use the geometric mean $\xi=(K_+K_-)^{1/4}/|\alpha|^{1/2}$, which is the same for both species. The penetration depth $\lambda$ is defined below, and $\kappa=\lambda/\xi$ is the Ginzburg-Landau parameter.

\subsection{London limit and superfluid stiffness}
\label{sec:London}

On scales larger than $\xi$, amplitude fluctuations are suppressed. Setting $\psi_\sigma=\psi_0e^{i\varphi_\sigma}$ in Eq.~(\ref{eq:GL}) gives $K_{\sigma,i}|D_i\psi_\sigma|^2=K_{\sigma,i}\psi_0^2\,(v^s_{\sigma,i})^2$, where $\bm v^s_\sigma=\nabla\varphi_\sigma-g\bm A$ is the gauge-invariant phase gradient. The anisotropic London free energy~\cite{Kogan1981,Tinkham1996} is therefore
\begin{equation}
f=\sum_\sigma\frac12\,\bm v^s_\sigma\cdot\hat\rho_\sigma\cdot\bm v^s_\sigma+f_{\rm int}+\frac{B^2}{8\pi},\qquad
\hat\rho_\sigma=\rho_0\,\openone+\sigma\rhoeta\,\tau_z,
\label{eq:london}
\end{equation}
with $\tau_z={\rm diag}(1,-1)$ acting on the spatial indices $(x,y)$. The isotropic and anisotropic parts of the stiffness are
\begin{equation}
\rho_0=\psi_0^2(K_++K_-),\qquad\rhoeta=\psi_0^2(K_+-K_-).
\label{eq:rho0eta}
\end{equation}
This is the form of the superfluid density tensor obtained in Ref.~\cite{Monkman2026} from the twofold symmetry of each spin species; see also Ref.~\cite{Wiedemann2026} for the superfluid response of altermagnetic superconductors. The supercurrent of species $\sigma$ is $\bm j_\sigma=-c\,\partial f/\partial\bm A=c\,g\,\hat\rho_\sigma\bm v^s_\sigma$.

At $T=0$ the stiffness follows directly from the mean-field state (Appendix~\ref{app:glcoef}). Near the band bottom $\rhoeta/\rho_0\simeq\eta/t$, and for the parameters of Fig.~\ref{fig:fs}(a) we find $\rhoeta/\rho_0=0.25$.

The total stiffness $\hat\rho_\up+\hat\rho_\dn=2\rho_0\openone$ is isotropic, as $C_{4z}\mathcal T$ requires. For a common phase gradient, Eq.~(\ref{eq:london}) gives the London equation $\nabla\times\nabla\times\bm A=-\lambda^{-2}\bm A$, with penetration depth
\begin{equation}
\lambda^{-2}=8\pi g^2\rho_0.
\label{eq:lambda}
\end{equation}
The flux quantum is $\Phi_0=hc/2e=2\pi/g$, and the lower critical field is $H_{c1}\simeq(\Phi_0/4\pi\lambda^2)\ln\kappa$ ~\cite{Kogan1981,Tinkham1996}. The difference $\hat\rho_\up-\hat\rho_\dn=2\rhoeta\tau_z$ converts a charge current into a transverse spin current, the spin-current dynamo effect~\cite{Monkman2026}. It is also what makes the vortex lattices of the two species incompatible.

\subsection{Couplings between the condensates}
\label{sec:couplings}

The term $f_{\rm int}$ in Eqs.~(\ref{eq:GL}) and~(\ref{eq:london}) collects the couplings between the two condensates.

\paragraph{Spin--orbit coupling}
SOC breaks $\mathrm U(1)_\up\times\mathrm U(1)_\dn$ down to the charge U(1). For the helical states it allows the internal Josephson coupling $-\tfrac12D(\psi_\up\psi_\dn^*+{\rm c.c.})\to-J\cos(\varphi_\up-\varphi_\dn)$, with $J=D\psi_0^2\propto\lambda_R^2$. For the chiral states the leading term is $(\psi_\up\psi_\dn^*)^2+{\rm c.c.}\propto\lambda_R^4$~\cite{Chung2009}. In the spin sector introduced in Sec.~\ref{sec:vortices}, the Josephson term locks the relative phase beyond the length $k_J^{-1}$, with $k_J^2=2J/\rho_0$. An explicit expression for $k_J$ in terms of $\lambda_R$ is given in Ref.~\cite{Monkman2026}.

\paragraph{Spin fluctuations}
In a collinear altermagnet without SOC, spin rotations about the N\'eel axis are an exact symmetry of the Hamiltonian and of the ordered state. Spin fluctuations flip electron spins only by emitting or absorbing magnons with $\Delta S_z=\pm1$, so the total $S_z$ of electrons and magnons is conserved. The term $\psi_\up\psi_\dn^*$ carries $\Delta S_z=2$ and is therefore forbidden to all orders. Generating it would require an anomalous average $\langle n_+n_+\rangle$ of the transverse N\'eel components $n_\pm=n_x\pm in_y$, which vanishes unless the order is static and non-collinear. Spin fluctuations do generate couplings that respect both U(1) symmetries. The most important are a density coupling $g_1|\psi_\up|^2|\psi_\dn|^2$ and the Andreev--Bashkin drag~\cite{Andreev1975}
\begin{equation}
f_{\rm drag}=\gamma\big[\psi_\up^*\psi_\dn(\bm D\psi_\up)\cdot(\bm D\psi_\dn)^*+{\rm c.c.}\big].
\label{eq:drag}
\end{equation}
In the London limit, $\psi_\up^*\psi_\dn(\bm D\psi_\up)\cdot(\bm D\psi_\dn)^*=\psi_0^4\,\bm v^s_\up\cdot\bm v^s_\dn$, so that
\begin{equation}
f_{\rm drag}=\rho_d\,\bm v^s_\up\cdot\bm v^s_\dn,\qquad\rho_d=2\gamma\psi_0^4.
\label{eq:dragL}
\end{equation}
A general drag tensor is constrained by $C_{4z}\mathcal T$ to satisfy $\hat\rho_d=\mathcal R^T\hat\rho_d^T\mathcal R$, with $\mathcal R$ the $90^\circ$ rotation matrix; only the isotropic part survives. Because the term is quartic, $\rho_d/\rho_0\propto\psi_0^2\propto(1-T/T_c)$, so drag is small near $T_c$. In weak coupling $\gamma$ vanishes~\cite{Chung2009}, consistent with the decoupled mean-field state. The magnetic dipole--dipole interaction, which also breaks spin-rotation symmetry, is too weak to matter (Appendix~\ref{app:glcoef}).

\section{Vortices and their interactions}
\label{sec:vortices}

\paragraph{Charge and spin sectors}
We first consider the isotropic part of Eq.~(\ref{eq:london}), including drag. Define the average and relative phases
\begin{equation}
\Omega=\tfrac12(\varphi_\up+\varphi_\dn),\qquad\varphi=\varphi_\up-\varphi_\dn,
\end{equation}
so that $\bm v^s_{\up,\dn}=\bm v^s_c\pm\bm w$, with $\bm v^s_c=\nabla\Omega-g\bm A$ and $\bm w=\tfrac12\nabla\varphi$. Substituting into Eq.~(\ref{eq:london})  and adding Eq.~(\ref{eq:dragL}) gives
\begin{equation}
f=\frac{K_c}{2}\big(\nabla\Omega-g\bm A\big)^2+\frac{K_s}{2}(\nabla\varphi)^2+\frac{B^2}{8\pi}+f_\eta,
\label{eq:sectors}
\end{equation}
with charge and spin stiffnesses
\begin{equation}
K_c=2(\rho_0+\rho_d),\qquad K_s=\tfrac12(\rho_0-\rho_d).
\end{equation}
The remaining term, $f_\eta=2\rhoeta(v^s_{c,x}w_x-v^s_{c,y}w_y)$, couples the two sectors; we return to it below. The charge sector is a conventional London superconductor with penetration depth $\lambda^{-2}=4\pi g^2K_c=8\pi g^2(\rho_0+\rho_d)$, which reduces to Eq.~(\ref{eq:lambda}) for $\rho_d=0$. The spin sector is a neutral superfluid that $\bm A$ does not screen. Positive drag therefore reduces the spin stiffness relative to the charge stiffness, as Fermi-liquid corrections do in $^3$He~\cite{Leggett1975,Chung2007,Chung2009}.

\paragraph{Fractional vortices}
A vortex with windings $(m_\up,m_\dn)$ of the two phases winds $\Omega$ by $2\pi m_c$ and $\varphi$ by $2\pi m_s$, where
\begin{equation}
m_c=\tfrac12(m_\up+m_\dn),\qquad m_s=m_\up-m_\dn.
\end{equation}
Far from the vortex the charge current vanishes, $\nabla\Omega=g\bm A$, so the enclosed flux is $m_c\Phi_0$. A spin-up vortex $(1,0)$ therefore carries flux $\Phi_0/2$ and a full winding of the relative phase. Away from its core, the down condensate counterflows, $\hat\rho_\dn\bm v^s_\dn=-\hat\rho_\up\bm v^s_\up$, so the far field is a pure spin current. Because the spin sector is unscreened, this costs an energy that grows logarithmically with the system size $R$~\cite{Babaev2002,Chung2007}.

\paragraph{Interactions}
Equation~(\ref{eq:sectors}) is a sum of two standard problems. A screened field $\frac{K}{2}(\nabla\Omega-g\bm A)^2+B^2/8\pi$ with windings $2\pi m_{1,2}$ gives a vortex self-energy $\pi Km^2\ln(\lambda/\xi)$ and a pair interaction $2\pi Km_1m_2K_0(r/\lambda)$, where $K_0$ is a modified Bessel function \cite{Tinkham1996}. A neutral field $\frac K2(\nabla\varphi)^2$ gives $\pi Km^2\ln(R/\xi)$ and $2\pi Km_1m_2\ln(R/r)$. The energy of a single half-quantum vortex is therefore
\begin{equation}
\varepsilon_{(1,0)}=\frac{\pi}{2}(\rho_0+\rho_d)\ln\frac\lambda\xi+\frac{\pi}{2}(\rho_0-\rho_d)\ln\frac R\xi,
\end{equation}
compared with $\varepsilon_{(1,1)}=2\pi(\rho_0+\rho_d)\ln(\lambda/\xi)$ for a composite vortex. A spin-up and a spin-down vortex at distance $r$ have $m_c=\tfrac12$ each and $m_s=\pm1$, so they interact via
\begin{equation}
V_{\up\dn}(r)=\pi(\rho_0+\rho_d)K_0\!\Big(\frac r\lambda\Big)-\pi(\rho_0-\rho_d)\ln\frac Rr.
\label{eq:Vud}
\end{equation}
For two vortices of the same spin the sign of the second term is reversed.

\paragraph{Consequences}
For $\rho_d=0$, the first term in Eq.\ \eqref{eq:Vud} is the magnetic repulsion and the second the spin-current attraction. Since $K_0(x)\simeq-\ln x$ for $x\ll1$, they cancel for $r\ll\lambda$: on scales where $\bm A$ is irrelevant, decoupled condensates cannot feel each other. For $r\gg\lambda$, $K_0$ decays exponentially and the logarithm confines HQVs of opposite spin. Because $xK_1(x)<1$, the force is attractive at all $r$. Drag leaves the residual short-range interaction $-2\pi\rho_d\ln r$:
\begin{itemize}
\item For $\rho_d<0$ it binds the cores.
\item For $\rho_d>0$ it splits a composite vortex into a bound pair of HQVs. Minimizing Eq.~(\ref{eq:Vud}), the separation $x=r^*/\lambda$ solves $xK_1(x)=(\rho_0-\rho_d)/(\rho_0+\rho_d)$. This gives $r^*\approx0.18\lambda$, $0.33\lambda$ and $0.52\lambda$ for $\rho_d/\rho_0=0.02$, $0.05$ and $0.1$.
\end{itemize}

\paragraph{Effect of anisotropy}
The term $f_\eta$ does not change the windings or the fluxes. It does change the shape of each vortex. The currents and the core of a spin-up vortex are elongated along $x$, the direction of larger stiffness, and those of a spin-down vortex along $y$ (Figs.~\ref{fig:glstripe} and~\ref{fig:glsnap}). In a composite vortex, $f_\eta$ makes the circulating charge current drive a quadrupolar spin current. By $C_{2z}$ symmetry, however, there is no force that displaces the two cores linearly. The full anisotropic problem is solved for arbitrary vortex arrangements in Sec.~\ref{sec:london}.

\section{Vortex lattice in the London regime}
\label{sec:london}

\subsection{Lattice energy}

Throughout, $a\equiv(\Phi_0/B)^{1/2}=n_v^{-1/2}$ denotes the vortex spacing, with $n_v=B/\Phi_0$ the density of vortices of each species. The London energy~\cite{Tinkham1996,Brandt1995} of an arbitrary arrangement of spin-up and spin-down vortices, with densities $n_\sigma(\bm r)=\sum_j\delta(\bm r-\bm R_{\sigma j})$, can be obtained in closed form, including the anisotropy and drag exactly (Appendix~\ref{app:london}). Writing the free energy in terms of the gauge-invariant superfluid velocities and the magnetic field, and minimizing over the longitudinal velocities and the field, leaves
\begin{equation}
F=\frac1{\mathcal A}\sum_{\bm q}\frac{(2\pi)^2}{2q^2}\Big[\bm n^\dagger\mathsf K\bm n-\frac{|\bm u^T\mathsf K\bm n|^2}{\bm u^T\mathsf K\bm u}\,\frac{q_\lambda^2}{q_\lambda^2+q^2}\Big],
\label{eq:Elatt}
\end{equation}
where $\mathcal A$ is the sample  area, $\bm n=(n_\up,n_\dn)^T$, $\bm u=(1,1)^T$, and $q_\lambda^2(\theta)=4\pi g^2\,\bm u^T\mathsf K\bm u$ is an angle-dependent inverse penetration depth. The $2\times2$ matrix $\mathsf K(\theta)$ in spin space is the transverse stiffness in the frame of $\bm q$. Without drag it is diagonal,
\begin{equation}
K_\sigma(\theta)=\frac{\det\hat\rho_\sigma}{\hat q\cdot\hat\rho_\sigma\cdot\hat q}=\frac{\rho_0^2-\rhoeta^2}{\rho_0+\sigma\rhoeta\cos2\theta},
\label{eq:Ktheta}
\end{equation}
with $\theta$ the angle of $\bm q$ to the $x$ axis. The first term in Eq.~(\ref{eq:Elatt}) is the unscreened interaction of each species, and the second the screening by the common magnetic field. The same calculation gives the field distribution of an arbitrary vortex arrangement, Eq.~(\ref{eq:Bq}). 

In a film of thickness $d\ll\lambda$ the stiffnesses become sheet stiffnesses, $\rho_{2D}=\rho_0d$, and $q_\lambda^2/(q_\lambda^2+q^2)$ is replaced by $q_\Lambda/(q_\Lambda+q)$, with $q_\Lambda^{-1}$ equal, in the isotropic case, to the Pearl length~\cite{Pearl1964},
\begin{equation}
\Lambda=2\lambda^2/d\gg \lambda.
\label{eq:Pearl}
\end{equation}
For periodic lattices, Eq.~(\ref{eq:Elatt}) becomes a sum over reciprocal lattice vectors, which we evaluate with a Gaussian core regulator, $\xi=0.02a$ (Appendix~\ref{app:london}).

\subsection{Locked lattice}

\begin{figure}[tbp]
\includegraphics[width=\columnwidth]{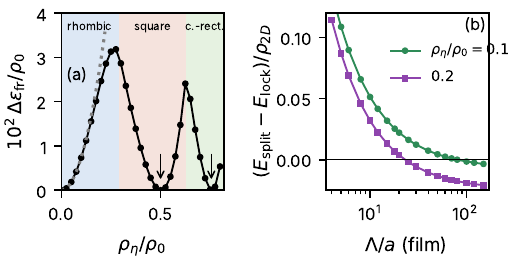}
\caption{London-regime lattice energetics. (a)~Frustration energy per vortex in the dense limit $a\ll\lambda$: the energy of the best locked lattice minus that of two independent sublattices, each stretched along its own soft axis. The dotted line is $0.74(\rhoeta/\rho_0)^2$; shading marks the shape of the best locked lattice (rhombic, diagonal square, centered rectangular). The frustration vanishes at $\rhoeta/\rho_0=1/2$ and $\sqrt{4/7}$ (arrows), Eq.~(\ref{eq:commens}). (b)~Thin film: energy of incommensurate sublattices minus that of the best locked lattice versus $\Lambda/a$. Negative values mean the sublattices unlock.}
\label{fig:london}
\end{figure}

If the two sublattices coincide ($n_\up=n_\dn$), the composite vortices see the kernel
\begin{equation}
K_{\rm tot}(\theta)=\frac{2\rho_0(\rho_0^2-\rhoeta^2)}{\rho_0^2-\rhoeta^2\cos^22\theta}.
\end{equation}
This is invariant under $C_4$ but not isotropic, much like the nonlocal corrections known to stabilize square lattices in conventional superconductors~\cite{Kogan1997}. The best locked lattice is a weakly distorted rhombic lattice for $\rhoeta/\rho_0\lesssim0.28$ (apex angle $57^\circ$ at $\rhoeta/\rho_0=0.2$) [Fig.~\ref{fig:sketch}(b)]. It is a square lattice with bonds along the diagonals for $\rhoeta/\rho_0\approx0.3$--$0.6$ [Figs.~\ref{fig:sketch}(c) and~\ref{fig:london}(a)], and a centered rectangular lattice with mirror axes along the diagonals at larger anisotropy. 

An interesting situation arises when $\rhoeta/\rho_0=1/2$: the diagonal square lattice is exactly triangular in each species' own rescaled metric, since $\sqrt{(\rho_0+\rhoeta)/(\rho_0-\rhoeta)}=\sqrt3$. There the frustration vanishes.
This is the first member of a discrete family. The rescaled metrics of the two species differ by a pure strain with principal stretches $\ell^{-2}$ and $\ell^2$, where $\ell^4=(\rho_0-\rhoeta)/(\rho_0+\rhoeta)=K_-/K_+$ is the rescaling parameter used again in Sec.~\ref{sec:hc2}. The frustration vanishes when this strain maps a triangular lattice onto a rotated triangular lattice. Let $\mathsf G$ be the Gram matrix of a triangular basis. The strain must then act on the basis as some integer matrix $M\in SL(2,\mathbb Z)$ with $\ell^4+\ell^{-4}=\mathrm{tr}(M^{\rm T}\mathsf GM\mathsf G^{-1})\equiv\Theta$, which gives
\begin{equation}
\left(\frac{\rhoeta}{\rho_0}\right)^2=\frac{\Theta-2}{\Theta+2},\qquad \Theta=\tfrac{10}{3},\ \tfrac{22}{3},\ 14,\ \tfrac{58}{3},\dots
\label{eq:commens}
\end{equation}
The first three values are $\rhoeta/\rho_0=1/2$, $\sqrt{4/7}\approx0.756$ and $\sqrt3/2$. The second zero is resolved in Fig.~\ref{fig:london}(a). There the common lattice is the centered rectangular one, with its shortest bond along a diagonal. Between the zeros the frustration rises to $\approx0.03\rho_0$ (near $\rhoeta/\rho_0\approx0.27$) and $\approx0.024\rho_0$ (near $0.63$, where the locked lattice changes from square to centered rectangular).

\subsection{Unlocking of the spin sublattices}
\label{sec:unlock}

Each species prefers its own triangular lattice stretched along its own soft axis, and the two preferred lattices are rotated by $90^\circ$ relative to each other. Forcing them onto one lattice costs the frustration energy $\Delta\varepsilon_{\rm fr}$ of Fig.~\ref{fig:london}(a), which is at most about $0.03\rho_0$ per vortex. Only the magnetostatic term locks the sublattices, and its locking energy vanishes in the dense limit: as $(\lambda/a)^{-2}$ per vortex in bulk, and as $a/\Lambda$ in a film. The sublattices therefore unlock into two mutually incommensurate HQV lattices [Fig.~\ref{fig:sketch}(d)] above a field $B^*$:
\begin{itemize}
\item \emph{Bulk.} $\lambda/a\gtrsim1.7$ for $\rhoeta/\rho_0=0.2$, i.e.\ $B^*\approx3\,\Phi_0/\lambda^2\approx35\,H_{c1}/\ln\kappa$. For $\rhoeta/\rho_0=0.1$, $\lambda/a\gtrsim3$, i.e.\ $B^*\approx9\,\Phi_0/\lambda^2$.
\item \emph{Films.} The locking energy is $\approx0.5\,\rho_{2D}\,a/\Lambda$, and unlocking occurs for $\Lambda/a\gtrsim23$ ($\rhoeta/\rho_0=0.2$) or $\gtrsim80$ ($0.1$) [Fig.~\ref{fig:london}(b)]. This gives $B^*\approx530\,\Phi_0/\Lambda^2\approx11$\,mT for $\Lambda=10\,\mu$m, and correspondingly less for larger $\Lambda$.
\end{itemize}
These estimates compare the locked lattice only against fully incommensurate sublattices. A commensurate superstructure could do better, so they bound $B^*$ from above.

\subsection{Effect of drag}

\begin{figure*}[tp]
\includegraphics[width=0.95\textwidth]{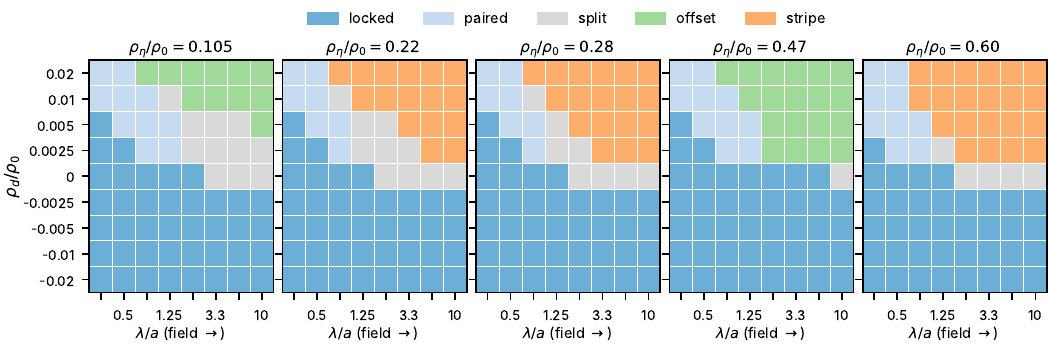}
\caption{London phase diagram of the bulk vortex lattice as a function of $\lambda/a$, where $a$ is the vortex spacing, so that the field increases to the right as $B\propto(\lambda/a)^2$, and the drag $\rho_d$, for five anisotropies $\rhoeta/\rho_0$, with $\xi=0.02a$. Phases: locked lattice of composite vortices; paired lattice with a small fixed displacement ($|\bm\tau|<0.25a$) between the species; incommensurate split sublattices; offset lattice with one vortex of each species per cell (honeycomb at $\rhoeta/\rho_0=0.105$, checkerboard at $0.47$); and the stripe crystal with two vortices of each species per cell.}
\label{fig:bulkphase}
\end{figure*}

Drag adds an interaction between the sublattices that does not decay in the dense limit, so it competes directly with the frustration. Negative drag binds the two species at the core scale, with energy $\sim2\pi|\rho_d|\ln(a/\xi)$ per vortex. Positive drag makes them repel. To map the competition we minimized Eq.~(\ref{eq:Elatt}) in bulk over four classes of states: the best locked lattice; all lattices with one spin-up and one spin-down vortex per cell, with free relative displacement $\bm\tau$; the incommensurate split state; and a crystal with two vortices of each species per cell. Figure~\ref{fig:bulkphase} shows the resulting phase diagram as a function of $\lambda/a$ and $\rho_d$ for five anisotropies. Five phases appear:
\begin{itemize}
\item \emph{Locked.} Negative drag locks the lattice at all fields studied, up to the highest, $\lambda/a=10$. Already $\rho_d=-0.0025\rho_0$ suffices, so unlocking requires $\rho_d\gtrsim-2\times10^{-3}\rho_0$ for $\rhoeta/\rho_0=0.2$--$0.3$.
\item \emph{Split.} Incommensurate sublattices [Fig.~\ref{fig:sketch}(d)] survive only in a narrow band $-2\times10^{-3}\lesssim\rho_d/\rho_0\lesssim5\times10^{-3}$, above the field $B^*$ of Sec.~\ref{sec:unlock}.
\item \emph{Paired.} At low fields, $\lambda/a\lesssim1$, positive drag displaces each spin-down vortex from its spin-up partner by a fixed vector of length $0.02$--$0.2\,a$, while magnetostatics keeps the two lattices identical [Fig.~\ref{fig:sketch}(e)].
\item \emph{Stripe crystal.} At higher fields and for generic anisotropy ($\rhoeta/\rho_0=0.22$, 0.28 and 0.6) positive drag of a few $10^{-3}\rho_0$ produces the stripe crystal of Fig.~\ref{fig:sketch}(f). Spin-up and spin-down vortices occupy alternating rows, with two vortices of each species per cell. At $\lambda/a=5$, $\rhoeta/\rho_0=0.28$ and $\rho_d=0.02\rho_0$ it lies $0.027\rho_0$ per vortex below the split state and $0.023\rho_0$ below the best lattice with one vortex of each species per cell.
\item \emph{Offset.} The CAK offset lattice [Fig.~\ref{fig:sketch}(g)] wins only at weak anisotropy ($\rhoeta/\rho_0=0.105$, where the spin-down vortices sit at the centroids of the spin-up triangles, by $\approx0.004\rho_0$) and near the commensurate value $1/2$, where it becomes a checkerboard.
\end{itemize}
The bulk diagram thus has the same topology as the thin-film one of Sec.~\ref{sec:films}. Its most important feature is that positive drag separates the HQVs in every case, either into displaced pairs or into crystals in which each HQV is isolated. The sign of $\rho_d$ is therefore the key microscopic input, which we compute in Sec.~\ref{sec:drag}.

\section{Near the upper critical field}
\label{sec:hc2}

Close to $H_{c2}$ the order parameter lies in the lowest Landau level (LLL), and the lattice is selected by the quartic terms~\cite{Abrikosov1957,Kleiner1964}. With anisotropic gradients, the spin-up problem becomes isotropic under $x'=\ell x$, $y'=y/\ell$ with $\ell^4=K_-/K_+$. This rescaling preserves the Landau gauge $\bm A=(-By,0)$. Hence $\psi_\up(\bm r)=\Phi(\ell x,y/\ell)$, where $\Phi$ is an isotropic LLL lattice function. The spin-down component uses $\ell\to1/\ell$. Both components have kinetic energy $\sqrt{K_+K_-}\,l_B^{-2}$, with magnetic length $l_B=(\Phi_0/2\pi B)^{1/2}$, so they share the same upper critical field, $H_{c2}=\Phi_0|\alpha|/(2\pi\sqrt{K_+K_-})=\Phi_0/2\pi\xi^2$.

Because the LLL condition ties each component's supercurrent to its own density, the Abrikosov--CAK analysis~\cite{Abrikosov1957,Chung2009} carries over with $K\to\sqrt{K_+K_-}$ (Appendix~\ref{app:lll}). We write $\psi_\sigma=\Psi_\sigma\phi_\sigma(\bm r)$, where $\phi_\sigma$ is an LLL lattice function normalized to $\langle|\phi_\sigma|^2\rangle=1$ and $\langle\cdots\rangle$ denotes a unit-cell average. Inserting this into Eq.~(\ref{eq:GL}) and eliminating the field modulation, the free energy at fixed lattice becomes $-\tilde\alpha^2/\beta_{\rm eff}$. Here $\tilde\alpha=|\alpha|(1-B/H_{c2})$, and $\beta_{\rm eff}$ is obtained by minimizing $-(x+y)+b_\up x^2+b_\dn y^2+b_3xy$ over $x=\Psi_\up^2\ge0$ and $y=\Psi_\dn^2\ge0$, with
\begin{align}
b_\sigma&=(1-\varepsilon)\langle|\phi_\sigma|^4\rangle,\nonumber\\
b_3&=-(2\varepsilon+g_2)\langle|\phi_\up|^2|\phi_\dn|^2\rangle+2\delta\,\Gamma.
\label{eq:hc2}
\end{align}
Here $\varepsilon=1/2\kappa^2$ comes from Meissner screening, which lowers both the self and cross terms. $g_2=-2g_1/\beta$ is the density coupling of Sec.~\ref{sec:couplings} in the sign convention of CAK~\cite{Chung2009}; it vanishes at weak coupling. The drag enters through $\Gamma=2{\rm Re}\langle\phi_\up^*\phi_\dn(\bm D\phi_\up)\cdot(\bm D\phi_\dn)^*\rangle$ and the dimensionless coefficient $\delta=\gamma|\alpha|/(\beta\sqrt{K_+K_-})$. Using Eqs.~(\ref{eq:rho0eta}) and~(\ref{eq:dragL}), $\delta$ equals the London ratio $\rho_d/\rho_0$ evaluated at $\psi_0^2=|\alpha|/\beta$, up to corrections of order $(\rhoeta/\rho_0)^2$. All $b$ coefficients are in units of $\beta/2$, and lengths in units of $l_B$ (Appendix~\ref{app:lll}). Three kinds of state compete:
\begin{itemize}
\item \emph{Locked}: a common lattice with an arbitrary relative shift $\bm\tau$ (coincident or offset).
\item \emph{Split}: each component on its own optimal lattice, triangular in its own metric. Here $\langle|\phi_\up|^2|\phi_\dn|^2\rangle=1$ and $\Gamma=0$ by incommensurability.
\item \emph{Stripe}: the two components on different but commensurate lattices, mirror images of each other that share a set of rows, with the spin-down rows midway between the spin-up rows. This is the LLL version of the stripe crystal found in the London regime (Secs.~\ref{sec:london} and~\ref{sec:films}). It resembles the vortex sheets of rotating two-component condensates~\cite{Kasamatsu2003}, but here it is driven by drag and anisotropy rather than by density repulsion.
\end{itemize}
In the isotropic case our numerics reproduce CAK: $\varepsilon$ favors coincident lattices, $\delta>0$ favors offset HQV lattices and $\delta<0$ coincident ones.

\begin{figure}[tbp]
\includegraphics[width=\columnwidth]{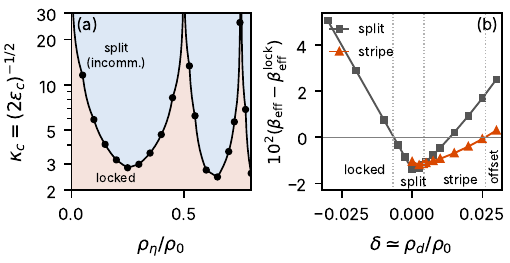}
\caption{Near-$H_{c2}$ phase competition. (a)~Critical Ginzburg--Landau parameter above which the split (incommensurate) lattice beats every locked lattice, without drag and with $g_2=0$. At the commensurate anisotropies $\rhoeta/\rho_0=1/2$ and $\sqrt{4/7}$ [Eq.~(\ref{eq:commens})], one lattice is optimal for both species and the locked state wins for all $\kappa$; $\kappa_c$ diverges on approaching them and as $\rhoeta\to0$. (b)~Dependence on drag at $\rhoeta/\rho_0=0.2$, $\kappa=10$: $\beta_{\rm eff}$ of the split lattice (squares) and of the stripe crystal (triangles) relative to the best locked lattice, which includes coincident and offset configurations. Dotted lines separate the ground states: locked for $\delta\lesssim-0.007$, split near $\delta=0$, stripe crystal for $0.004\lesssim\delta\lesssim0.026$, and the CAK offset lattice beyond.}
\label{fig:hc2}
\end{figure}

The anisotropy changes the picture qualitatively [Fig.~\ref{fig:hc2}(a)]. Without drag, $b_3$ is only of order $\varepsilon$. It cannot compensate the frustration, which is $O(1)$ in units of $\beta$. The split lattice therefore wins unless $\kappa\lesssim6$ at $\rhoeta/\rho_0=0.1$, or $\kappa\lesssim2.5$--$5$ for $\rhoeta/\rho_0=0.15$--$0.4$ and $0.6$--$0.7$. The exceptions are narrow windows around the commensurate anisotropies of Eq.~(\ref{eq:commens}), where one lattice is optimal for both species. Near $\rhoeta/\rho_0=1/2$, $\kappa_c$ rises steeply: $\kappa_c\approx8$ at $0.45$ and $\approx13$ at $0.525$. In strongly type-II materials the vortex state near $H_{c2}$ is thus generically a pair of incommensurate HQV lattices. Drag of either sign restores commensurability [Fig.~\ref{fig:hc2}(b)]. Negative drag, $\delta\lesssim-0.007$, gives the locked lattice. Positive drag first stabilizes the stripe crystal, for $0.004\lesssim\delta\lesssim0.026$ at $\rhoeta/\rho_0=0.2$ and $\kappa=10$, and only beyond that the offset lattice of CAK. The stripe crystal thus replaces the CAK offset lattice over most of the physically relevant range of positive drag. With $\delta>0$ the HQVs are separated in every case.

\section{Ginzburg--Landau simulations}
\label{sec:gl}

\begin{figure}[tbp]
\includegraphics[width=0.9\columnwidth]{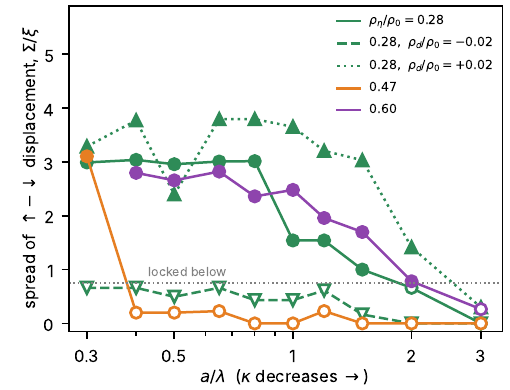}
\caption{Ground states of the lattice Ginzburg--Landau functional, Eq.~(\ref{eq:GL}), at fixed flux density $B\approx0.11H_{c2}$ (triangular lattice constant $a=8\xi$, which exceeds $(\Phi_0/B)^{1/2}$ by $7.5\%$). The ratio $a/\lambda$ is varied through the penetration depth, i.e., through $\kappa=\lambda/\xi=8/(a/\lambda)\approx2.7$--$27$, at fixed $a/\xi$; in the London limit, where $a/\lambda$ is the only parameter, increasing $a/\lambda$ is equivalent to lowering the field at fixed $\lambda$. Shown is the spread $\Sigma$ of the displacement between each spin-up vortex and its nearest spin-down vortex in the lowest-energy state, versus $a/\lambda$, for three anisotropies without drag (solid lines) and for $\rhoeta/\rho_0=0.28$ with drag $\rho_d/\rho_0=-0.02$ (dashed) and $+0.02$ (dotted). Open symbols mark commensurate (locked) states, $\Sigma<0.75\xi$, i.e., locked to within the grid resolution of $0.5\xi$; filled symbols mark split states. The $\rhoeta/\rho_0=0.6$ data are from a 364-vortex box in which the locked lattice fits with 0.3\% strain. Representative ground states are shown in Fig.~\ref{fig:glsnap}.}
\label{fig:gl}
\end{figure}

To test the London and LLL predictions at intermediate fields, we minimized a lattice discretization of Eq.~(\ref{eq:GL}), with $K_\pm=1\pm\rhoeta/\rho_0$. For three anisotropies, $\rhoeta/\rho_0=0.28$, 0.47 and 0.6, and up to ten values of $a/\lambda$ between 0.3 and 3, we relaxed seven starting configurations each (split, locked and random). The anisotropies have been chosen such that in periodic boxes the competing lattices fit at identical field. The field is fixed at $B\approx0.11H_{c2}$, and $a/\lambda$ is varied through $\kappa$. At this field the triangular lattice constant is $8\xi$. In this section, in Figs.~\ref{fig:gl}, \ref{fig:glstripe} and~\ref{fig:glsnap}, and in Appendix~\ref{app:numerics} we use it as $a$, so that $a/\lambda=8\xi/\lambda$ exceeds $(\Phi_0/B)^{1/2}/\lambda$ by $7.5\%$; this difference is immaterial for the comparisons below. Since $a/\lambda$ is the only parameter of the London theory, we refer to larger $a/\lambda$ as lower fields when comparing with it. The 175 minima contain 48--60 vortices of each species; box geometries, starting states and convergence are described in Appendix~\ref{app:numerics}. 

We classify each state by the spread $\Sigma$ of the displacement between every spin-up vortex and its nearest spin-down vortex: a small spread means a commensurate (locked) state, a large spread split sublattices.

\begin{figure*}[tp]
\includegraphics[width=0.95\textwidth]{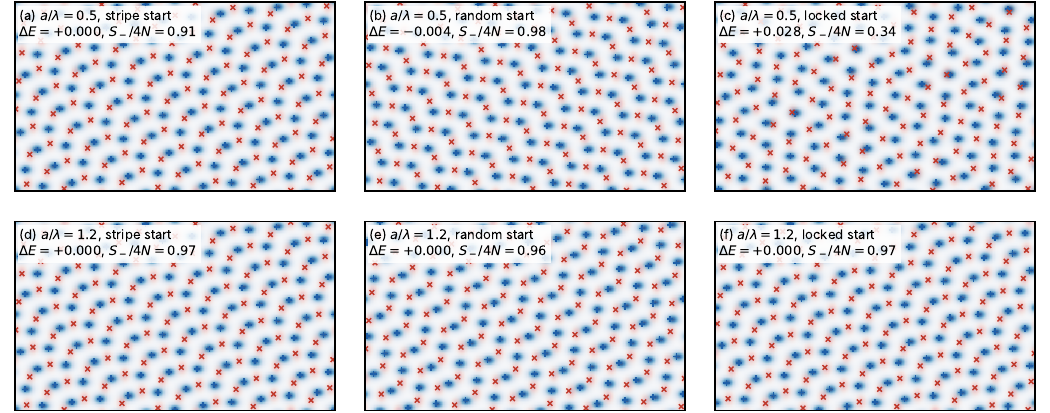}
\caption{GL test of the stripe crystal at $\rhoeta/\rho_0=0.28$ and $\rho_d=0.02\rho_0$, in a box fitted to it (112 vortices of each species). $|\psi_\up|^2$ in blue with spin-up vortices ($+$), and $|\psi_\dn|^2$ in red with spin-down vortices ($\times$).  Top row $a/\lambda=0.5$, bottom row $a/\lambda=1.2$. Columns show the minima reached from the stripe crystal, from the best of three random configurations, and from the best of two locked lattices. $\Delta E$ is the energy per vortex relative to the stripe start, in units of $f_0\xi^2$, and $S_-/4N$ the peak of the spin structure factor normalized to its value for a perfect stripe crystal. Random starts at $a/\lambda=0.5$ form the mirror-related stripe variant.}
\label{fig:glstripe}
\end{figure*}

\paragraph{Results}
The lowest-energy states are summarized in Fig.~\ref{fig:gl}, and representative states are shown in Fig.~\ref{fig:glsnap}:
\begin{itemize}
\item \emph{$\rhoeta/\rho_0=0.28$}, where the London frustration is largest. The sublattices are fully split ($\Sigma\approx3\xi$) for $a/\lambda\le0.8$ [Fig.~\ref{fig:glsnap}(a)]. At lower fields the splitting decreases gradually, to $\Sigma\approx1.5\xi$ at $a/\lambda=1$--$1.2$ and $\approx1\xi$ at $a/\lambda=1.5$. At $a/\lambda=2$, locked and split states are degenerate to within $10^{-5}$ of the energy per vortex, and at $a/\lambda=3$ the lattice is locked, $0.02f_0\xi^2$ per vortex below the split state. Runs started from the locked lattice relax away from it at all $a/\lambda\le1.5$.
\item \emph{$\rhoeta/\rho_0=0.47$}, close to the special anisotropy $1/2$, where the frustration is tiny. The composite lattice is commensurate for all $a/\lambda\ge0.4$ [Fig.~\ref{fig:glsnap}(b)], in some cases with a uniform core-scale shift of $\approx0.9\xi$. Split states lie higher, by up to $0.027f_0\xi^2$ per vortex, where $f_0=\alpha^2/\beta$; for comparison, the condensation energy per vortex is $\approx55f_0\xi^2$. Only at the highest density, $a/\lambda=0.3$, is the split state marginally lower.
\item \emph{$\rhoeta/\rho_0=0.6$}, with intermediate frustration. In the original box the locked diagonal-square lattice suffers $\approx10\%$ strain, so we repeated the calculation in the large box with 0.3\% strain. The result is unchanged: the locked lattice is not stable for $a/\lambda\le1.5$. Runs started from it relax into split configurations with $\Sigma\approx1.7$--$2.8\xi$ [Fig.~\ref{fig:glsnap}(c)], and they end 0.001--0.02$f_0\xi^2$ per vortex below the runs started from split states. These large-box runs reached the iteration limit while still lowering their energy, so the split states they reach are upper bounds on the true minimum. Only at $a/\lambda=2$ do both starts converge to the same nearly locked state, with $\Sigma\approx0.8\xi$ and a mean shift of $0.6\xi$; at $a/\lambda=3$ both reach the locked lattice.
\end{itemize}

\paragraph{Comparison with London theory}
The anisotropies unlock in the order set by the London frustration energy of Fig.~\ref{fig:london}(a): first $\rhoeta/\rho_0=0.28$, then $0.6$, and $0.47$ only at the highest field. This confirms the central role of the frustration. Quantitatively, unlocking at $\rhoeta/\rho_0=0.28$ sets in at lower fields ($a/\lambda\approx2$--$3$, with $\Sigma$ growing gradually as the field increases) than the London estimate ($a/\lambda\approx0.6$--$0.7$, i.e., $\lambda/a\approx1.5$--$1.7$ in Fig.~\ref{fig:bulkphase}). We attribute this to the anisotropic vortex cores, which the London theory neglects and which add a core-scale contribution to the frustration. The London values of $B^*$ quoted in Sec.~\ref{sec:london} should therefore be regarded as upper bounds.

\paragraph{Other observations}
In all solutions the cores of the two species are elongated along perpendicular axes, the basis of the STM signature discussed in Sec.~\ref{sec:exp}. In an isotropic system with positive drag, $\rho_d/\rho_0=0.05$, we find the offset lattice of Sec.~\ref{sec:london}: the down vortices sit at the centers of the up cells, with a mean up--down distance of $0.53a\approx a/\sqrt3$.

\paragraph{Drag}
At $\rhoeta/\rho_0=0.28$ a drag of only 2\% of $\rho_0$ is enough to change the lattice qualitatively  as indicated by dashed and dotted lines in Fig.~\ref{fig:gl}.
For $\rho_d/\rho_0=-0.02$ the lattice is locked at every field, although without drag it is split for $a/\lambda\le1.5$. For $a/\lambda\ge1.5$ the up and down vortices coincide to within $0.06\xi$. At higher fields each down vortex sits within $\approx0.4$--$0.7\xi$ of an up vortex, about one grid spacing [Fig.~\ref{fig:glsnap}(d)], a core-scale disorder rather than splitting. This agrees with the London estimate that negative drag of order $10^{-3}\rho_0$ already restores locking.

For $\rho_d/\rho_0=+0.02$ the sublattices stay apart for all $a/\lambda\le2$, with mean up--down distances of 1.6--4.2$\xi$ [Figs.~\ref{fig:glsnap}(e) and (f)]; only at the lowest field, $a/\lambda=3$, do they come within $0.2\xi$ of each other, the GL counterpart of the paired lattice of Sec.~\ref{sec:london}. These states have a large $\Sigma$, but $\Sigma$ does not distinguish incommensurate sublattices from the stripe crystal, in which the nearest up--down displacement alternates between two mirror-related vectors. The structure factor $S_-(\bm q)=|n_\up(\bm q)-n_\dn(\bm q)|^2/N$, which reaches $4$ at the stripe wavevector of a perfect stripe crystal, does: for $0.4\le a/\lambda\le1$ the lowest states have $\max S_-/4N=0.92$--$1.0$, at a period $0.91a=0.98(\Phi_0/B)^{1/2}$ for $a/\lambda\le0.8$, close to the period $0.96(\Phi_0/B)^{1/2}$ of the London stripe crystal in films (Sec.~\ref{sec:films}). The smaller $\Sigma$ at $a/\lambda=0.5$ in Fig.~\ref{fig:gl} reflects a different stripe variant in the box, not weaker splitting. These boxes do not fit the stripe crystal, so we tested it separately below.

\paragraph{Stripe crystal}
To test the stripe crystal directly, we used a box fitted to it at $\rhoeta/\rho_0=0.28$, with 112 vortices of each species and 1.6\% strain, and $\rho_d=0.02\rho_0$. At $a/\lambda=0.5$ and $1.2$ we relaxed the stripe crystal, three random configurations and two locked lattices (Fig.~\ref{fig:glstripe}). Random starts form the stripe crystal spontaneously. At $a/\lambda=1.2$ one of them reaches it to within $10^{-4}f_0\xi^2$ per vortex [Fig.~\ref{fig:glstripe}(e)]; the other two end in defected states 0.012--0.023$f_0\xi^2$ higher. At $a/\lambda=0.5$ all three form stripes with $\max S_-/4N=0.91$--$0.98$, along the mirror-related diagonal, and end within $0.005f_0\xi^2$ per vortex of the stripe start, the best of them $0.004f_0\xi^2$ below it [Fig.~\ref{fig:glstripe}(b)]. The locked lattice is unstable. At $a/\lambda=1.2$ the London-optimal locked lattice relaxes into the stripe crystal itself [Fig.~\ref{fig:glstripe}(f)]; at $a/\lambda=0.5$ the locked starts end in partially ordered split states $\gtrsim0.028f_0\xi^2$ per vortex above the stripes [Fig.~\ref{fig:glstripe}(c)]. The stripe crystal is thus the GL ground state for positive drag at intermediate fields, as the London and LLL calculations predict.

\section{Thin films, spin--orbit coupling and Majorana modes}
\label{sec:films}

\begin{figure*}[tp]
\centering
\includegraphics[width=0.95\textwidth]{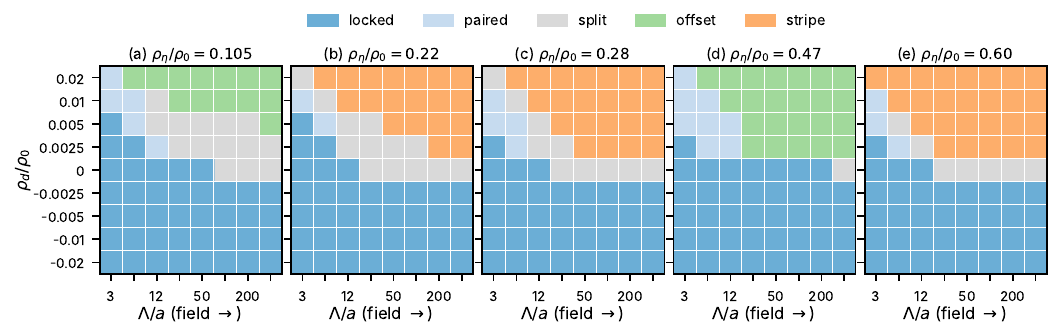}
\caption{Film phase diagram with drag, from lattice sums ($\xi=0.02a$). Ground state versus Pearl length $\Lambda/a$ and drag $\rho_d/\rho_0$ for five anisotropies. Since $\Lambda/a\propto B^{1/2}$ at fixed $\Lambda$, the field increases to the right. Locked: coincident sublattices. Paired: one up and one down vortex per cell, displaced by $\lesssim0.1a$. Split: incommensurate sublattices. Offset: one vortex of each species per cell, displaced by a large fraction of the lattice spacing. Stripe: two vortices of each species per cell in alternating rows. The corresponding lattice geometries are sketched in Fig.~\ref{fig:sketch}(b)--(g).}
\label{fig:phase}
\end{figure*}

In a film of thickness $d\ll\lambda$ the magnetic field couples opposite-spin vortices only on length scales exceeding the Pearl length $\Lambda$ defined in Eq.~(\ref{eq:Pearl}), which can be tens to hundreds of micrometers in thin films. In samples smaller than $\Lambda$ the two condensates are effectively independent, so a single-spin vortex costs exactly half a composite one. The lattice structure is then controlled by the frustration and the drag, and HQVs may be expected to emerge generically.

The spin sector is unaffected, while the charge sector acquires the Pearl kernel. Without drag, the interaction~(\ref{eq:Vud}) becomes
\begin{equation}
V_{\up\dn}(r)=\pi\rho_{2D}\int_0^\infty\!dx\,\frac{1-J_0(xr/\Lambda)}{x(x+1)},
\label{eq:Pscreen}
\end{equation}
with $\rho_{2D}=\rho_0d$. It reduces to a weak linear attraction $\pi\rho_{2D}r/\Lambda$ for $r\ll\Lambda$ and to logarithmic confinement only beyond $\Lambda$.  Drag, in contrast, couples the condensates directly and is not weakened in films.

\paragraph{Vortex lattice in films}
The lattice sums of Sec.~\ref{sec:london} assume two perfect Bravais lattices. To test this in films we relaxed free point vortices, 180--364 of each species in a periodic box, interacting through the anisotropic London kernel with Pearl screening Eq.\ \eqref{eq:Pscreen}, from eight starting states per point (Appendix~\ref{app:numerics}). Below a threshold $\Lambda^*$ every start relaxes into the locked lattice; above it the ground state is split. The thresholds, $\Lambda^*/a\approx73$, 18, 16, 372 and 18 for $\rhoeta/\rho_0=0.105$, 0.22, 0.28, 0.47 and 0.6, agree with the lattice sums (77, 21, 18, 376 and 21) to within 15\%, the lattice sums slightly overestimating the field needed to unlock the lattices (Fig.~\ref{fig:film}). For generic anisotropy, therefore, a film with $\Lambda/a\gtrsim20$, that is $B\gtrsim400\,\Phi_0/\Lambda^2$, hosts an unlocked lattice of HQVs in the absence of SOC.

\paragraph{Drag in films}
Drag changes this picture qualitatively, because in a film it competes only with the weak Pearl-screened magnetic attraction. We mapped the phase diagram in the $(\Lambda/a,\rho_d/\rho_0)$ plane with lattice sums in Fig.~\ref{fig:phase}. For each point we compared the best locked lattice, the incommensurate split state, all lattices with one up and one down vortex per cell, and a crystal with two of each per cell. Five phases appear, identical to those identified in bulk samples. The key difference is that phases with isolated HQVs occur here at much lower applied fields owing to the much longer effective penetration depth $\lambda\gg\lambda$.

To check the stripe crystal without assuming its structure, we relaxed a system of free point vortices in a box that fits the crystal with 1.6\% strain (224 vortices of each species, $\rhoeta/\rho_0=0.28$, $\Lambda/a=100$). The crystal is stable for $\rho_d/\rho_0=0.01$ and 0.02, and its energy agrees with the lattice sum to $3\times10^{-4}\rho_{2D}$ per vortex. A random initial state relaxes into the same crystal. In boxes that do not fit it, relaxation produces stripes with the same period, rotated by up to $8^\circ$ and slightly higher in energy.

In films the sign of $\rho_d$ is therefore decisive: negative drag binds the HQVs into composite vortices, and positive drag separates them into ordered crystals in which every HQV is isolated by a distance of order $a/2$.

\paragraph{Spin-orbit coupling}
Rashba SOC limits vortex fractionalization by coupling the two condensates through an internal Josephson term $-J\cos\varphi$ with $J\sim \lambda_R^2$ in the helical state; ($J_2\cos{2\varphi}$  for chiral pairing with weaker $J_2\sim \lambda_R^4$, Sec.~\ref{sec:couplings}). An HQV winds the relative phase $\varphi$ by $2\pi$. Beyond the length $k_J^{-1}$ this winding collapses into a $2\pi$ soliton (a phase-slip line in $\varphi$, with $\varphi=0$ and $2\pi$ on its two sides) attached to the vortex and terminating on an HQV of opposite spin; its tension $\sim\rho_{2D}k_J$ confines the pair. In the chiral state the string instead splits into two $\pi$ walls separating genuinely distinct domains, $\varphi=0$ and $\pi$. Meanwhile an incommensurate HQV lattice varies $\varphi$ on the scale $a$ at an energy cost $\sim J$ per unit area. Requiring this confinement to remain weak, and neighboring vortex-core modes to remain well separated, gives the window
\begin{equation}
\xi\ll a\lesssim(\rhoeta/\rho_0)\,k_J^{-1}.
\end{equation}
Thus the HQV regime survives finite SOC provided the Josephson locking length remains sufficiently long compared with the vortex spacing. Weak Rashba coupling and low carrier density are favorable; the estimate is conservative because the relative phase can partially relax.

\paragraph{Vortex core zero modes}
For closed Fermi surfaces, an isolated HQV carries a single Majorana zero mode~\cite{Read2000,Ivanov2001}. A composite vortex instead contains two such modes, one per spin; in the nonrelativistic limit their degeneracy is protected only by $S_z$ conservation, and SOC can mix and split them. Thus separated HQVs are the relevant defects for retaining isolated Majorana modes once weak SOC is included.

The microscopic calculation of Sec.~\ref{sec:drag} gives $\rho_d>0$ precisely where the Fermi surfaces are closed and $|C_\sigma|=1$ [Eq.~(\ref{eq:chern})], and $\rho_d<0$ beyond the Lifshitz point, where $C_\sigma=0$ and the vortices carry no protected zero modes. In a lattice the modes of neighboring vortices of the same spin hybridize, with an amplitude $\sim e^{-r/\xi}\cos(k_Fr)$, into a narrow Majorana band; without SOC, modes of opposite spin do not hybridize at all because $S_z$ is conserved. In the regimes identified here the vortex spacing is large compared with $\xi$. In films, unlocking requires $\Lambda/a\gtrsim20$, which at realistic $\Lambda/\xi$ still leaves $a\gg\xi$. In bulk, $a\approx0.6\lambda=0.6\kappa\xi$ at $B^*$. Only near $H_{c2}$, where $a\sim\xi$, do the zero modes merge into a broad band, and there the language of individual Majorana modes loses its meaning. The anisotropic cores make the hybridization anisotropic, so in the stripe crystal the modes of each species couple most strongly along the rows.

Finally, a field along the N\'eel axis couples to $|\psi_\up|^2-|\psi_\dn|^2$ and splits the transition into two~\cite{Chung2009}. Between the two transitions, every vortex is a single-spin vortex. Just below the lower transition, the fluxes $\Phi_0\rho_\sigma/(\rho_\up+\rho_\dn)$ are unequal and the confinement is weak.

\section{Microscopic theory of the spin drag}
\label{sec:drag}

At mean-field level the two spin species are decoupled and $\rho_d=0$, consistent with the vanishing of the corresponding GL coefficient in weak coupling~\cite{Chung2009}. Drag first appears at second order in the interspecies interaction $H_{\up\dn}=N^{-1}\sum_{\bm q}V(\bm q)\,n_{\up\bm q}n_{\dn,-\bm q}$. Here $N$ is the number of lattice sites and $V(\bm q)=U-2V_1(\cos q_x+\cos q_y)$ includes an on-site term and the nearest-neighbor interaction of Ref.~\cite{Monkman2026}. A uniform superflow of species $\sigma$ is imposed by a twist $\bm A_\sigma$ of the single-particle momenta. The Cooper pairs then carry momentum $2\bm A_\sigma$, which corresponds to the phase gradient $\bm v^s_\sigma=2\bm A_\sigma$ of Sec.~\ref{sec:London}, so $\rho_d=\tfrac14\partial^2(F/N)/\partial A_{\up x}\partial A_{\dn x}$. To linear order the twist only Doppler-shifts the quasiparticle energies, $E_\pm(\bm k)=\pm E_{\bm k\sigma}+\bm A_\sigma\cdot\bm v_\sigma(\bm k)$, with $E_{\bm k\sigma}=[\xi_\sigma^2+|\Delta_\sigma(\bm k)|^2]^{1/2}$ the quasiparticle energy of Sec.~\ref{sec:model}, and $\bm v_\sigma(\bm k)=\nabla_{\bm k}\xi_\sigma$ is the band velocity. As shown in Appendix~\ref{app:drag}, the exact second-order free energy, $F^{(2)}=-\tfrac12\sum_{\bm q}V(\bm q)^2T\sum_\nu\chi_\up\chi_\dn$, then yields at $T=0$
\begin{equation}
\rho_d=\frac{1}{8N^3}\sum_{\bm q,\bm k,\bm p}V(\bm q)^2\,\frac{\mathcal W_\up(\bm k,\bm q)\,\mathcal W_\dn(\bm p,\bm q)}{\big[\bar E_\up(\bm k,\bm q)+\bar E_\dn(\bm p,\bm q)\big]^3},
\label{eq:rhod}
\end{equation}
with $\mathcal W_\sigma(\bm k,\bm q)=C_\sigma(\bm k,\bm k+\bm q)\,w^x_\sigma(\bm k,\bm q)$. Here $\bar E_\sigma=E_{\bm k\sigma}+E_{\bm k+\bm q,\sigma}$ is the energy of a broken pair, $C_\sigma\ge0$ the density coherence factor, and $\bm w_\sigma(\bm k,\bm q)=\bm v_\sigma(\bm k+\bm q)-\bm v_\sigma(\bm k)$.

Equation~(\ref{eq:rhod}) has a transparent structure. The interaction creates a virtual state with one broken spin-up pair and one broken spin-down pair. Each broken pair couples to the flow of its own condensate through the velocity difference $\bm w_\sigma$. The denominators and coherence factors are positive, so the sign of $\rho_d$ is the sign of the correlation between $w_\up^x$ and $w_\dn^x$:
\begin{itemize}
\item \emph{Galilean limit.} For $\xi=k^2/2m$, $\bm w=\bm q/m$ for all $\bm k$, and Eq.~(\ref{eq:rhod}) is manifestly positive. This is the Andreev--Bashkin entrainment~\cite{Andreev1975,Fil2005}, which reduces the spin stiffness below the charge stiffness, as in $^3$He~\cite{Leggett1975}.
\item \emph{Small $\bm q$ on a lattice.} Here $w_\sigma^x\simeq q_x\,\partial^2_{k_x}\xi_\sigma+q_y\,\partial_{k_x}\partial_{k_y}\xi_\sigma$, which is set by the local inverse mass. With closed, electron-like Fermi surfaces both species have positive curvature, so $\rho_d>0$. Beyond the Lifshitz point $\mu=-4\eta$ the Fermi surfaces open into quasi-one-dimensional sheets [Fig.~\ref{fig:fs}(b)]. The spin-down sheets then extend across $|k_x|>\pi/2$, where $\partial_{k_x}^2\xi_\dn$ changes sign. Carriers of one species become partly hole-like along the flow, and the small-$q$ correlation turns negative, as in Coulomb drag between electron and hole layers. Drag of either sign is likewise known in lattice models of two-component superfluids~\cite{Kaurov2005,Sellin2018}.
\end{itemize}

\begin{figure}[tbp]
\includegraphics[width=\columnwidth]{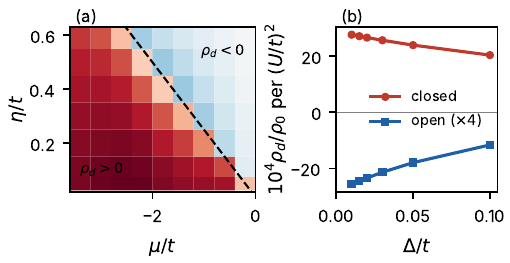}
\caption{Second-order spin drag from Eq.~(\ref{eq:rhod}) with on-site interaction $U$. (a)~Sign of $\rho_d$ over $(\mu,\eta)$ at $\Delta=0.05t$. The color scale is ${\rm sign}(\rho_d)\sqrt{|\rho_d|/\max|\rho_d|}$. The sign changes at the Lifshitz line $\mu=-4\eta$ (dashed). (b)~Dependence on gap amplitude for the closed [Fig.~\ref{fig:fs}(a)] and open [Fig.~\ref{fig:fs}(b)] cases. Both converge to finite values as $\Delta\to0$.}
\label{fig:drag}
\end{figure}

We evaluate Eq.~(\ref{eq:rhod}) with a fast Fourier transform method that makes grids of up to $1024^2$ sites accessible (Appendix~\ref{app:drag}). Figure~\ref{fig:drag}(a) shows that the sign change follows the Lifshitz line $\mu=-4\eta$ over the entire range $\eta=0.05$--$0.6t$. Magnitudes are converged in grid size and saturate as $\Delta\to0$ [Fig.~\ref{fig:drag}(b)]:
\begin{itemize}
\item at the parameters of Ref.~\cite{Monkman2026}, $\rho_d/\rho_0\to+2.9\times10^{-3}(U/t)^2$;
\item at $\mu=-1.5t$, $\eta=0.4t$, $\rho_d/\rho_0\to-6.6\times10^{-4}(U/t)^2$.
\end{itemize}
With closed Fermi surfaces, contributions are positive at all $\bm q$, and $\rho_d>0$ for every interaction profile we tried. With open Fermi surfaces, small $\bm q$ contributes negatively and large $\bm q$ positively. Spin fluctuations peaked at $\bm q=0$, the relevant case for an altermagnet whose order does not enlarge the unit cell, give $\rho_d<0$. An interaction weighted toward $(\pi,\pi)$ gives $\rho_d>0$.

For $U\sim2$--$3t$ these numbers give $\rho_d/\rho_0\sim+0.01$--$0.03$ in the closed-Fermi-surface regime. This is several times larger than the few-$10^{-3}\rho_0$ drag needed to reorganize the vortex lattice (Secs.~\ref{sec:london}--\ref{sec:films}): the microscopic interaction therefore lies well inside, rather than close to the boundary of, the fractionalized regime. It splits composite vortices into HQV pairs at low fields and stabilizes the stripe crystal (or, at weak anisotropy and near $\rhoeta/\rho_0=1/2$, the offset lattice) at high fields (Figs.~\ref{fig:hc2},~\ref{fig:bulkphase} and~\ref{fig:phase}). This regime also has $\rhoeta/\rho_0\approx0.25$--$0.6$, which brackets the two frustration maxima near $0.27$ and $0.63$. Conversely, in the open regime $\rho_d/\rho_0\sim-(3\text{--}6)\times10^{-3}$, whose magnitude exceeds both the bulk unlocking bound ($|\rho_d|\lesssim2\times10^{-3}\rho_0$) and the film locking threshold ($\rho_d\approx-2.5\times10^{-3}\rho_0$, Sec.~\ref{sec:films}). Thus the same microscopic calculation places the open-Fermi-surface regime on the bound side of the transition, where HQVs recombine into composite vortices.

\section{Experimental signatures and material candidates}
\label{sec:exp}

Vortex fractionalization has several experimentally distinctive signatures, most notably the perpendicular core anisotropies that identify the two HQV species even without spin resolution: 
\begin{itemize}
\item \emph{Scanning tunneling microscopy (STM).} The vortex cores of the two species are elongated along perpendicular crystal axes (Figs.~\ref{fig:glstripe} and~\ref{fig:glsnap}). Conventional STM imaging of an offset or split lattice should therefore see elliptical cores alternating in orientation by $90^\circ$. In the stripe crystal of Sec.~\ref{sec:london} the orientation alternates from row to row, so the image consists of parallel rows of perpendicular ellipses. A composite lattice shows $C_4$-symmetric cores instead. Spin-polarized STM can additionally resolve the spin polarization of the subgap core states~\cite{Chung2009}.
\item \emph{Small-angle neutron scattering (SANS).} For a commensurate HQV lattice, SANS sees half of the Bragg peaks extinguished~\cite{Chung2009}. Incommensurate sublattices instead produce two distorted, mutually rotated sets of Bragg peaks. The stripe crystal has a doubled unit cell and therefore adds superlattice peaks at the stripe wavevector, which are visible because the two species carry different flux weights $K_\sigma(\theta)$ along it. The Bragg intensities follow from the form factor~(\ref{eq:Bq}), in which each species is weighted by its transverse stiffness $K_\sigma(\theta)$ along $\bm G$, so the intensities of the two sets of peaks of a split lattice differ and depend on direction.
\item \emph{Scanning magnetometry.} Scanning SQUID and NV-center magnetometry measure the flux of individual vortices. They can identify $\Phi_0/2$ vortices directly where these are well separated: in samples smaller than $\Lambda$, where a single-spin vortex costs half the energy of a composite one (Sec.~\ref{sec:films}), and in dilute arrays at low fields. In the dense split lattices the field modulation on the scale of $a$ is weak, because $a\lesssim\lambda$ or $a\ll\Lambda$.
\item \emph{Muon spin rotation ($\mu$SR).} The field distribution of a split lattice, given by Eq.~(\ref{eq:Bq}), has reduced modulation, which shows up in the muon spin rotation lineshape.
\item \emph{Lattice transitions.} Because $\rho_d/\rho_0\propto(1-T/T_c)$, temperature-driven transitions between locked and split lattices are expected.
\end{itemize}

The energy differences between competing lattices are small: the frustration energy is at most $\approx0.03\rho_0$ per vortex, and the stripe crystal wins over its competitors by $\approx0.02$--$0.03\rho_0$. In bulk these energies are per unit length of vortex line, so they are multiplied by the length over which the lines are straight, and thermal fluctuations matter only in the vortex-liquid region close to $H_{c2}$. In thin films they are energies per vortex, $\sim10^{-2}k_BT_{\rm BKT}$, since $k_BT_{\rm BKT}\simeq\pi\rho_{2D}$ for composite vortices. The lattice structures are then expected to be resolved only well below $T_{\rm BKT}$, and pinning, which acts on individual vortices, can compete. Clean films of several unit cells thick, or bulk crystals, are therefore preferable.

As for candidate materials, the ESP state of Refs.~\cite{Brekke2023,Zhu2023,Carvalho2024,Heung2024,Monkman2026,Fradkin2026} requires metallic altermagnets with large spin splitting. The lattice frustration mechanism based on the opposite anisotropy in addition requires the altermagnet to have $d$-wave symmetry. Two recent experiments reported hints of superconductivity in layered vanadium oxychalcogenide Na$_{2-x}$V$_2$Se$_2$O below 16.3 K \cite{Sun2026SC} and in CsV$_2$Se$_2$O below 3 K under compression \cite{Li2026SC}. These belong to the family of metallic altermagnetic candidates AV$_2$X$_2$O ($A$ = Na, K, Rb,
Cs; $X$ = Se, Te) in some of which angle-resolved photoemission showed pronounced spin-splitting with $d$-wave symmetry \cite{Jiang2024, Zhang2024}. Subsequent neutron diffraction studies of these materials~\cite{Sun2025,Yang2026,Xie2026} as well as first principles density functional
studies \cite{Thapa2026} however reported a G-type bulk magnetic structure 
with antiferromagnetic interplane order. This would make them {\em surface altermagnets}
\cite{Lange2026,Leeb2026} defined as materials with bulk antiferromagnetic order and spin-split bands near their surfaces due to the locally broken inversion symmetry. It has been argued recently that the leading superconducting instability in surface altermagnets is also the ESP state~\cite{Franz2026}.  
The bulk anisotropy averages out by a screw symmetry in this case but the HQV lattice could still be stabilized by the spin drag effect. Also, thin films with an odd number of layers retain a net anisotropy $\rhoeta/\rho_0$ that decreases with the number of layers. Such films are therefore natural candidates for the thin-film regime of Sec.~\ref{sec:films}. 

\section{Conclusions}

We have shown that altermagnetic electronic structure can drive the thermodynamic fractionalization of conventional vortices into half-quantum vortices. In the nonrelativistic equal-spin-triplet state, two complementary consequences of spin-split bands promote this instability: geometric frustration between orthogonal condensate anisotropies and an intercomponent Andreev--Bashkin drag generated by spin fluctuations. Together they stabilize HQV matter over a substantial portion of the magnetic phase diagram in bulk and thin films.

The frustration mechanism is specific to $d$-wave altermagnets. The two spin condensates favor incompatible vortex metrics, so a locked composite lattice pays a finite frustration energy while the magnetostatic locking energy decreases at high vortex density. This drives fractionalization into distinct HQV sublattices except at discrete commensurate anisotropies. The resulting vortex matter includes mutually incommensurate lattices and stripe crystals rather than small distortions of a conventional Abrikosov lattice.

A second key result is that Fermi-surface topology controls the sign of the Andreev--Bashkin drag. Closed spin-split Fermi surfaces give positive drag and favor separated HQVs, whereas open Fermi surfaces beyond the Lifshitz transition give negative drag and bind them into composite vortices. The same transition changes the Chern number of each spin condensate from $\pm1$ to 0. Thus the electronic topology that favors vortex fractionalization is also the topology for which an isolated HQV binds a Majorana zero mode. Away from $H_{c2}$ these modes are weakly hybridized because the vortex spacing exceeds the coherence length.

The predicted phases have direct experimental signatures, most notably core shapes that reveal the spin of each HQV even in conventional STM (Sec.~\ref{sec:exp}). These results make vortex matter a direct probe of the interplay among altermagnetism, unconventional superconductivity, and topology.

Further work should quantify the effects of realistic spin--orbit coupling and material-specific band structures, and determine the Majorana-band structure of the ordered HQV phases.

\begin{acknowledgments}
The author is indebted to Tomas Jungwirth, Dominik Kriegner,
Niclas Heinsdorf, Subir Sachdev, Jairo Sinova and Libor \v{S}mejkal  
for stimulating discussions and correspondence. 
The work presented in this paper was supported by NSERC
and by CIFAR. The author acknowledges the Aspen Center for
Physics, which is supported by National Science Foundation grant PHY-2210452, where part of the work was completed.

{\em AI Use Disclosure:} 
 The author used Claude (Anthropic; Opus 5.5 ) as a research assistant throughout this work. Directed by the author, the AI wrote and ran the numerical codes for London lattice sums, free-vortex relaxation in films, the lowest-Landau-level calculation, the lattice Ginzburg-Landau minimization, and the evaluation of the second-order drag coefficient. The Ginzburg-Landau parameter sweeps were run on the author's computer. Claude  drafted parts of the text which the author subsequently rewrote and edited; checked the manuscript for internal consistency; 
verified the bibliography. The author formulated the problem and the model, chose the calculations to perform, interpreted the results, decided on revisions to the analysis and presentation, and determined the scientific content and conclusions. The author reviewed all derivations, code outputs, figures and text, and takes full responsibility for the content of this paper.
\end{acknowledgments}

\appendix
\section{Ginzburg--Landau coefficients and superfluid stiffness}
\label{app:glcoef}

\paragraph{Gor'kov expansion}
The coefficients follow from the standard Gor'kov expansion of the mean-field free energy. For a gap function $\Delta_\sigma\phi_\sigma(\bm k)$ with Fermi-surface average $\langle|\phi_\sigma|^2\rangle_{\rm FS}=1$,
\begin{align}
\alpha&=N_\sigma(0)\ln\frac{T}{T_c},\qquad
\beta=\frac{7\zeta(3)N_\sigma(0)}{8\pi^2T_c^2}\langle|\phi_\sigma|^4\rangle_{\rm FS},\nonumber\\
K_{\sigma,i}&=\frac{7\zeta(3)N_\sigma(0)}{16\pi^2T_c^2}\big\langle|\phi_\sigma|^2\,v_{\sigma,i}^2\big\rangle_{\rm FS},
\label{eq:GLcoef}
\end{align}
where $N_\sigma(0)$ is the density of states per spin at the Fermi level and $\bm v_\sigma(\bm k)=\nabla_{\bm k}\xi_\sigma$ is the band velocity. Since $C_{4z}\mathcal T$ maps one species onto the other, $N_\up(0)=N_\dn(0)$. The anisotropy $K_+\neq K_-$ reflects the anisotropic Fermi velocities of each species.

Equation~(\ref{eq:GL}) uses one order parameter per spin. In general, each spin species has two $p$-wave components, $p_x$ and $p_y$, which are not related by symmetry because each species has only $C_{2z}$ symmetry. The relative amplitude and phase of the two components are massive modes, locked by the quartic terms. At long wavelengths they can be integrated out, which leaves a single field $\psi_\sigma$ for the energetically preferred combination. Their effect is absorbed into $K_\pm$.

\paragraph{Phase stiffness}
At $T=0$ the stiffness can be computed directly from the mean-field state. A uniform phase gradient $\bm v^s_\sigma$ corresponds to Cooper pairs with momentum $\bm v^s_\sigma$. Expanding the ground-state energy of Eq.~(\ref{eq:HMF}) to second order gives (Appendix~\ref{app:drag})
\begin{equation}
\rho_\sigma^{ij}=\frac{1}{4N}\sum_{\bm k}\frac12\Big(1-\frac{\xi_\sigma}{E_{\bm k\sigma}}\Big)\,\frac{\partial^2\xi_\sigma(\bm k)}{\partial k_i\partial k_j},
\label{eq:rhomicro}
\end{equation}
in units with $\hbar=1$ and lattice constant 1. The stiffness is the inverse-mass tensor averaged over the occupied states, with no paramagnetic contribution in a fully gapped state. Near the band bottom $\rho_0\propto n_e$.

\paragraph{Dipolar interaction}
The magnetic dipole--dipole interaction breaks spin-rotation symmetry even without SOC, as in $^3$He~\cite{Leggett1975}. Relative to the condensation energy it is of order $\mu_0\mu_B^2N(0)\sim10^{-5}$, with $N(0)$ the density of states per unit volume. This gives a locking length $\xi_D\sim300\,\xi$, too weak to affect any of the results in this paper.

\section{London energy of arbitrary vortex configurations}
\label{app:london}

Here we derive Eq.~(\ref{eq:Elatt}) in terms of gauge-invariant quantities. Let the vortices of species $\sigma$ sit at positions $\bm R_{\sigma j}$, with density $n_\sigma(\bm r)=\sum_j\delta(\bm r-\bm R_{\sigma j})$.

\paragraph{Fluxoid constraint}
The free energy depends only on the gauge-invariant superfluid velocities $\bm v^s_\sigma=\nabla\varphi_\sigma-g\bm A$ and on the field $B=\hat z\cdot\nabla\times\bm A$,
\begin{equation}
F=\int d^2r\Big[\frac12\sum_{\sigma\sigma'}\bm v^s_\sigma\cdot\hat\rho_{\sigma\sigma'}\cdot\bm v^s_{\sigma'}+\frac{B^2}{8\pi}\Big],
\end{equation}
where we write the stiffness, including drag, as a $2\times2$ matrix in spin space whose entries are spatial tensors, $\hat\rho_{\sigma\sigma}=\hat\rho_\sigma$ and $\hat\rho_{\up\dn}=\hat\rho_{\dn\up}=\rho_d\openone$. The vortices enter only through the fluxoid constraint of each species,
\begin{equation}
\hat z\cdot\nabla\times\bm v^s_\sigma=2\pi n_\sigma-gB.
\label{eq:fluxoid}
\end{equation}
In Fourier space, at wavevector $\bm q$ with angle $\theta$ to the $x$ axis, we decompose $\bm v^s_\sigma(\bm q)=v^s_{\sigma t}\hat t+v^s_{\sigma l}\hat l$ with $\hat l=\hat q$ and $\hat t=\hat z\times\hat q$. Equation~(\ref{eq:fluxoid}) fixes the transverse components,
\begin{equation}
v^s_{\sigma t}=-\frac{i}{q}\big(2\pi n_\sigma-gB\big),
\end{equation}
while the longitudinal components $v^s_{\sigma l}$ are unconstrained.

\paragraph{Longitudinal velocities}
The $v^s_{\sigma l}$ appear only quadratically and are minimized over. Their Euler--Lagrange equations furnish the conservation laws $\nabla\cdot\bm j_\sigma=0$ of the two species' currents. Minimization replaces the transverse stiffness by its Schur complement,
\begin{equation}
\mathsf K(\theta)=\mathsf P_{tt}-\mathsf P_{tl}\mathsf P_{ll}^{-1}\mathsf P_{lt},\qquad(\mathsf P_{ee'})_{\sigma\sigma'}=\hat e\cdot\hat\rho_{\sigma\sigma'}\cdot\hat e',
\end{equation}
with $\hat e,\hat e'\in\{\hat t,\hat l\}$. Without drag $\mathsf K$ is diagonal and given by Eq.~(\ref{eq:Ktheta}): the current of each species must be divergence-free on its own, and only the transverse stiffness in the frame of $\bm q$ survives. The energy becomes a quadratic form in the field alone,
\begin{equation}
F=\frac1{\mathcal A}\sum_{\bm q}\Big[\frac{(2\pi\bm n-gB\bm u)^\dagger\mathsf K(2\pi\bm n-gB\bm u)}{2q^2}+\frac{|B|^2}{8\pi}\Big],
\label{eq:FB}
\end{equation}
with $\bm n=(n_\up,n_\dn)^T$ and $\bm u=(1,1)^T$.

\paragraph{Magnetic field}
Minimizing Eq.~(\ref{eq:FB}) over $B$ gives the field distribution,
\begin{equation}
B(\bm q)=\Phi_0\,\frac{\bm u^T\mathsf K\bm n}{\bm u^T\mathsf K\bm u}\,\frac{q_\lambda^2}{q_\lambda^2+q^2},\qquad q_\lambda^2(\theta)=4\pi g^2\,\bm u^T\mathsf K\bm u,
\label{eq:Bq}
\end{equation}
with $\Phi_0=2\pi/g$ and $q_\lambda$ an angle-dependent inverse penetration depth; without drag, $q_\lambda^2=\lambda^{-2}\sum_\sigma K_\sigma/2\rho_0$. For composite vortices, $n_\up=n_\dn=n$, the weight $\bm u^T\mathsf K\bm n/\bm u^T\mathsf K\bm u$ reduces to $n$ and Eq.~(\ref{eq:Bq}) to the London form factor. For HQVs each species contributes flux weighted by its own transverse stiffness in the direction of $\bm q$. Substituting Eq.~(\ref{eq:Bq}) back gives
\begin{equation}
F=\frac1{\mathcal A}\sum_{\bm q}\frac{(2\pi)^2}{2q^2}\Big[\bm n^\dagger\mathsf K\bm n-\frac{|\bm u^T\mathsf K\bm n|^2}{\bm u^T\mathsf K\bm u}\,\frac{q_\lambda^2}{q_\lambda^2+q^2}\Big],
\label{eq:ElattApp}
\end{equation}
which is Eq.~(\ref{eq:Elatt}). The first term is the unscreened interaction of each species, and the second the screening by the common magnetic field. Two limits check the result:
\begin{itemize}
\item For a single isotropic species the bracket reduces to $K\,|n|^2\,q^2/(q^2+\lambda^{-2})$. This reproduces the London interaction $2\pi K\,K_0(r/\lambda)$.
\item For the isotropic two-species problem it reproduces Eq.~(\ref{eq:Vud}).
\end{itemize}

\paragraph{Thin films}
For a film of thickness $d\ll\lambda$ the stiffnesses become sheet stiffnesses, $\rho_{2D}=\rho_0d$, and $B$ denotes the normal field at the film. The stray field above and below the film carries energy $|B(\bm q)|^2/4\pi q$ per unit area, which replaces $|B|^2/8\pi$ in Eq.~(\ref{eq:FB}). The same minimization replaces $q_\lambda^2/(q_\lambda^2+q^2)$ by $q_\Lambda/(q_\Lambda+q)$ in Eqs.~(\ref{eq:Bq}) and~(\ref{eq:ElattApp}), with $q_\Lambda=2\pi g^2\,\bm u^T\mathsf K_{2D}\bm u$. In the isotropic case $q_\Lambda^{-1}$ equals the Pearl length $\Lambda=2\lambda^2/d$~\cite{Pearl1964}.

\paragraph{Lattices}
For a lattice with vortex spacing $a$, $n_\sigma(\bm q)$ is nonzero only at reciprocal lattice vectors $\bm G$, where $n_\sigma(\bm G)=n_ve^{-i\bm G\cdot\bm\tau_\sigma}$. Here $n_v$ is the vortex density of each species and $\bm\tau_\sigma$ a sublattice offset. The energy per vortex is then a lattice sum over $\bm G\neq0$; the $\bm G=0$ term is fixed by the average field. For incommensurate sublattices the cross terms average to zero. We evaluate the sums with a Gaussian core regulator $e^{-\xi^2G^2}$, $\xi=0.02a$, and minimize over lattice shape and relative displacement (Appendix~\ref{app:numerics}). Doubling $\xi$ changes the bulk unlocking fields of Sec.~\ref{sec:unlock} by a few percent and the film thresholds by about 15\%. It also lifts the exact zeros of the frustration energy, Eq.~(\ref{eq:commens}), by an amount of order $(\xi/a)^2$.

\section{Lowest-Landau-level calculation}
\label{app:lll}

\paragraph{Magnetization in the LLL}
The LLL condition for the spin-up component reads $(\sqrt{K_+}D_x+i\sqrt{K_-}D_y)\psi_\up=0$. Substituting $\sqrt{K_+}D_x\psi_\up=-i\sqrt{K_-}D_y\psi_\up$ into the supercurrent $j_x\propto K_+{\rm Im}(\psi_\up^*D_x\psi_\up)$, and similarly for $j_y$, gives $\bm j_\up\propto\sqrt{K_+K_-}\,\nabla\times(\hat z|\psi_\up|^2)$. The same holds for spin down. The magnetization of each component is therefore proportional to its local density, exactly as in the isotropic case.

We use units with $l_B=1$ and the Landau gauge $\bm A=(-y,0)$, with $\bm D=\nabla-i\bm A$. An isotropic LLL lattice state with primitive vectors $(a_1,0)$ and $(a_2\cos\vartheta,a_2\sin\vartheta)$, where $a_1a_2\sin\vartheta=2\pi$, is \cite{Abrikosov1957}
\begin{equation}
\Phi(\bm r)=\sum_m e^{i\pi(a_2\cos\vartheta/a_1)m(m-1)}e^{ik_mx}e^{-(y+k_m)^2/2},
\end{equation}
with $k_m=2\pi m/a_1$. Lattices of arbitrary orientation are obtained by rotating $\Phi$ and applying the gauge transformation $\chi=\tfrac{sc}{2}(x^2-y^2)+s^2xy$, where $s=\sin\phi$ and $c=\cos\phi$ for rotation angle $\phi$. The component of species $\sigma$ on physical lattice $L$ is $\Phi$ built on the rescaled lattice ${\rm diag}(\ell_\sigma,\ell_\sigma^{-1})\,L$ and evaluated at ${\rm diag}(\ell_\sigma,\ell_\sigma^{-1})\,\bm r$, with $\ell_\up=\ell$ and $\ell_\dn=1/\ell$. A relative shift $\bm\tau$ carries the factor $e^{-i\tau_yx}$. Averages are computed on a $36^2$--$64^2$ grid over the unit cell, and covariant derivatives by finite differences.

We checked the construction against known results: $\beta_A=1.1596$ (triangular) and $1.1803$ (square)~\cite{Kleiner1964}; the LLL condition $(\sqrt{K_+}D_x+i\sqrt{K_-}D_y)\psi=0$ holds to $10^{-7}$; and both components have kinetic energy $\sqrt{K_+K_-}$. The locked energy is minimized over lattice shape, orientation and $\bm\tau$ using Nelder--Mead minimization from multiple starting points. For the stripe crystal, spin up occupies the lattice spanned by $s\hat e$ and $d\hat q+\tfrac14s\hat e$, spin down the mirror lattice spanned by $s\hat e$ and $d\hat q+\tfrac34s\hat e$, shifted by $\tfrac12d\hat q+t\,s\hat e$, with $sd=2\pi$. Both are sublattices of an index-2 supercell, over which all averages are taken. We minimize over the stripe direction $\hat q$, the ratio $s/d$ and the registry $t$. Fixing the row shifts at $\pm\tfrac14$ costs less than $3\times10^{-4}\rho_0$ per vortex in the London limit. As checks, the averages $\langle|\phi_\sigma|^4\rangle$ reproduce those of each lattice computed separately, and for $\delta=0$ the stripe crystal lies above the split state, as it must.

\section{London lattice sums and GL numerics}
\label{app:numerics}

\paragraph{London lattice sums}
Equation~(\ref{eq:Elatt}) is summed over reciprocal lattice vectors up to $|\bm G|\sim25\times2\pi/a$. We minimize over the aspect ratio, apex angle and orientation of the lattice, plus the relative shift for locked states. For drag, the $2\times2$ stiffness matrix in spin space is projected onto transverse and longitudinal components before $\bm A$ is eliminated.

\begin{figure*}[tp]
\centering
\includegraphics[width=0.9\textwidth]{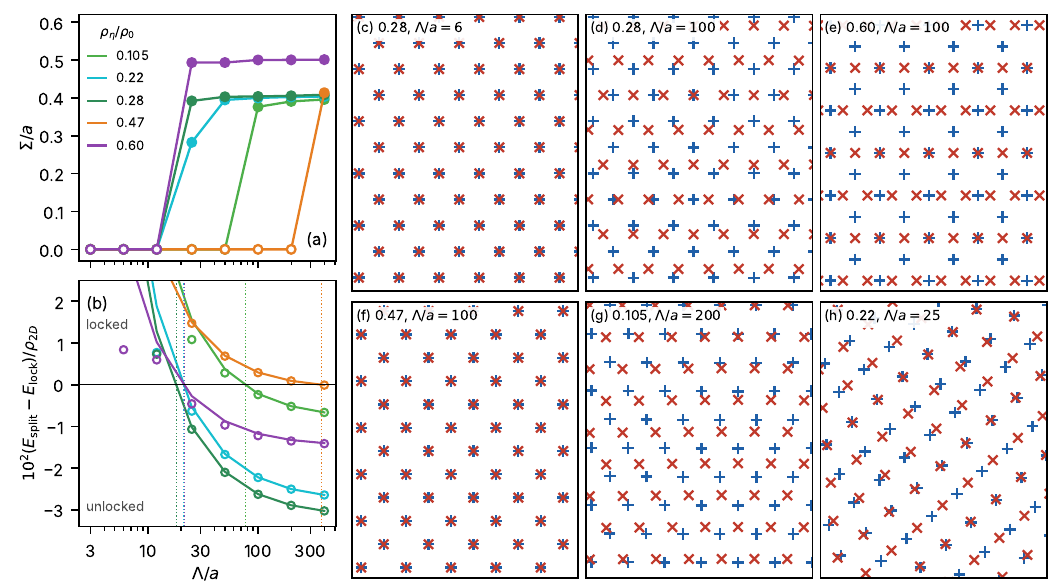}
\caption{Vortex lattices in a thin film from relaxation of free point vortices with the London--Pearl interaction ($\xi=0.02a$). (a)~Spread $\Sigma$ of the up$\to$down displacement in the ground state versus $\Lambda/a$ for five anisotropies $\rhoeta/\rho_0$. Open symbols: locked; filled: split. (b)~Energy per vortex of the split state relative to the locked one, $E_{\rm split}-E_{\rm lock}$, in units of $\rho_{2D}$; negative values mean unlocking, as in Fig.~\ref{fig:london}(b). Symbols: best split state found by relaxation; lines: perfect-lattice sums; dotted verticals: lattice-sum thresholds. Missing symbols at small $\Lambda/a$ mean that no split state survives relaxation. $E_{\rm lock}$ is the strain-free locked lattice sum. (c)--(h)~Sections of relaxed configurations; spin-up vortices are blue ($+$), spin-down vortices red ($\times$). (c),~(f) locked; (d),~(g) incommensurate; (e) regular composite; (h) disordered, near threshold.}
\label{fig:film}
\end{figure*}

\paragraph{Free-vortex relaxation in films}
Figure~\ref{fig:film} summarizes the relaxation runs of Sec.~\ref{sec:films}. We used five anisotropies, $\Lambda/a=3$--$400$, and eight starting states per point (split, locked and random). Below the threshold $\Lambda^*$ every start, including split and random ones, relaxes into the locked lattice; above it the ground state is split, with $\Sigma\approx0.4a$ [Fig.~\ref{fig:film}(a)]. Free relaxation always lowers the split energy slightly below the perfect-lattice value [Fig.~\ref{fig:film}(b)], so, as in bulk, the lattice sums slightly overestimate the field needed to unlock. In addition:
\begin{itemize}
\item The split states depend on the anisotropy. They are incommensurate for $\rhoeta/\rho_0=0.105$ and 0.28 [Figs.~\ref{fig:film}(d) and (g)], disordered close to threshold [Fig.~\ref{fig:film}(h)], and a regular composite lattice for $\rhoeta/\rho_0=0.6$ [Fig.~\ref{fig:film}(e)], where $\ell^2=1/2$ lets the two stretched lattices share many reciprocal vectors.
\item Near the commensurate anisotropy $1/2$ the lattice stays locked up to $\Lambda/a\approx370$ [Fig.~\ref{fig:film}(f)].
\end{itemize}

\paragraph{GL simulations}
The GL functional is discretized on an $N_x\times N_y$ grid. Link variables $e^{-iA_{ij}}$ represent the vector potential, and a seam gauge carries $N_v$ flux quanta through the torus. The free energy and its analytic gradient (checked against finite differences to $10^{-8}$) are minimized with L-BFGS. Vortices are located from the gauge-invariant phase winding of each component around plaquettes.

\paragraph{Box geometry and starting states}
We work on a torus with fixed total flux and choose the box so that the competing lattices can be compared within one box at identical field. For the anisotropies we study, $\ell^2=[(\rho_0-\rhoeta)/(\rho_0+\rhoeta)]^{1/2}$ is rational ($\ell^2=3/4$, $3/5$ and $1/2$ for $\rhoeta/\rho_0=0.28$, $0.47$ and $0.6$). This allows the preferred stretched-triangular lattices of both species to fit the same rectangular box exactly. The London-optimal locked lattice of Sec.~\ref{sec:london} then fits with small strain: 1.2\% (rhombic, $\rhoeta/\rho_0=0.28$) and 2.5\% (diagonal square, $0.47$). For $\rhoeta/\rho_0=0.6$ the diagonal square lattice needs a larger box; with 364 vortices of each species its strain is 0.3\%.

For $\rhoeta/\rho_0=0.28$ and 0.47 at ten values of $a/\lambda$ (0.3, 0.4, 0.5, 0.65, 0.8, 1, 1.2, 1.5, 2 and 3), and for $\rhoeta/\rho_0=0.6$ at five (0.3, 0.5, 0.8, 1.2 and 2), we relaxed seven starting configurations:
\begin{itemize}
\item two split configurations, with different relative offsets;
\item locked lattices on the preferred lattice of either species;
\item the London-optimal locked lattice;
\item two random configurations.
\end{itemize}
Each starting configuration was prepared with temporary pinning potentials, which were then removed before free minimization. The resulting 175 minima contain 48--60 vortices of each species. For $\rhoeta/\rho_0=0.6$ we repeated the comparison of split and London-optimal locked starts in the large box at nine values, $0.4\le a/\lambda\le3$. At $\rhoeta/\rho_0=0.28$ we added drag, $\rho_d/\rho_0=\pm0.02$, at the same ten values of $a/\lambda$, starting from split, locked, offset and random configurations.

\paragraph{Convergence and limitations}
The simulations use 48--60 vortices per species at $B\approx0.11H_{c2}$, which lies between the London and LLL regimes. In the 48--60-vortex boxes, a minority of runs from locked or random starts reached the iteration limit without full convergence; at every point a converged run reaches the lowest energy found. The 14 large-box runs at $a/\lambda\le1.5$ also reached the limit ($2.5\times10^5$ steps); because their locked starts were still moving away from the locked lattice, this does not affect the conclusion that the locked lattice is unstable there. In the stripe-crystal box, the random and locked starts at $a/\lambda=0.5$ and one defected random start at $a/\lambda=1.2$ reached the iteration limit ($1.5\times10^5$ steps) while still lowering their energy; their stripe order was already fully developed.

\begin{figure*}[tp]
\includegraphics[width=0.9\textwidth]{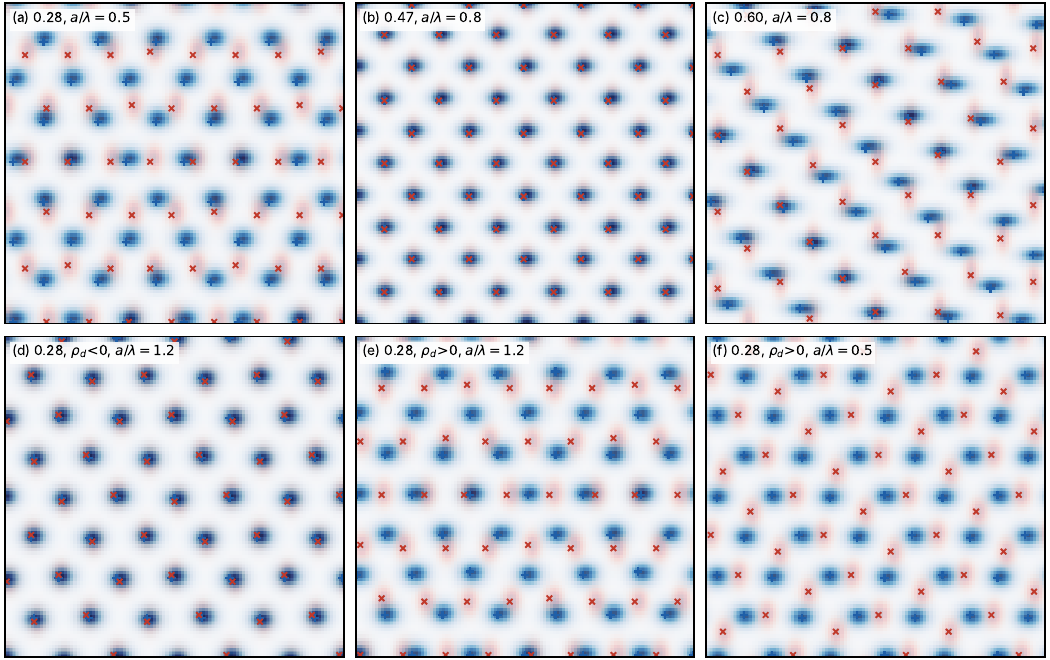}
\caption{Representative GL ground states from the runs of Fig.~\ref{fig:gl}: $|\psi_\up|^2$ in blue with spin-up vortices ($+$), and $|\psi_\dn|^2$ in red with spin-down vortices ($\times$). (a)--(c)~No drag; (c) shows a section of the large box. (d)~Negative drag, $\rho_d/\rho_0=-0.02$, locks the lattice. (e), (f)~Positive drag, $\rho_d/\rho_0=+0.02$, keeps the sublattices apart; in these boxes, which do not fit the stripe crystal, stripe order is partial [compare Fig.~\ref{fig:glstripe}].}
\label{fig:glsnap}
\end{figure*}

\paragraph{Production runs}
The runs of Figs.~\ref{fig:gl} and~\ref{fig:glsnap} use grid spacing $0.5\xi$ and a triangular lattice constant $a=8\xi$ (Sec.~\ref{sec:gl}). The boxes are built from $N_x\times N_y=111\times96$, $124\times107$ and $113\times118$ grids for $\rhoeta/\rho_0=0.28$, $0.47$ and $0.6$, containing 48, 60 and 60 vortices of each species. We used $\lambda=8\xi/x$ with $x=a/\lambda$ between 0.3 and 3. Pinned configurations were first relaxed for 8000 L-BFGS steps; the pins were then removed and the free energy minimized for up to $1.5\times10^5$ steps, with tolerance $10^{-15}$ on the relative energy change. Starting configurations that relax into the same minimum agree in energy to 8--9 significant digits. The large box for $\rhoeta/\rho_0=0.6$ is a $294\times274$ grid with 364 vortices of each species, and was minimized for up to $2.5\times10^5$ steps. The drag runs at $\rhoeta/\rho_0=0.28$ use the $111\times96$ box and up to $1.5\times10^5$ steps.

\paragraph{Film simulations}
For films we minimize the London energy of $N$ point vortices of each species,
\begin{equation}
E=\frac{1}{2\mathcal A}\sum_{\bm q\neq0}\frac{(2\pi)^2}{q^2}e^{-\xi^2q^2}\Big[\bm n^\dagger\mathsf K\bm n-\frac{|\bm u^T\mathsf K\bm n|^2}{\bm u^T\mathsf K\bm u}\,\frac{q_\Lambda}{q_\Lambda+q}\Big],
\end{equation}
where $\bm n(\bm q)$ holds the Fourier transforms of the two vortex densities and $q_\Lambda=\bm u^T\mathsf K\bm u/2\rho_{2D}\Lambda$, with all stiffnesses now sheet stiffnesses. We evaluate it by a particle-mesh method: each vortex is a normalized Gaussian of width $\xi$ on a periodic grid of spacing $\xi/1.5$, which supplies the factor $e^{-\xi^2q^2}$. The gradient is analytic, and we minimize with L-BFGS. For perfect lattices the energies agree with direct lattice sums to $10^{-8}\rho_{2D}$ per vortex. Each box is commensurate with both stretched triangular lattices, $\ell^2\in\{9/10,4/5,3/4,3/5,1/2\}$, and holds 180--364 vortices of each species. Locked starting states use the best locked lattice embedded in the box with a strain of 0.3--6\%. Because this strain raises their energy, we compare with the strain-free lattice sum $E_{\rm lock}$ instead. For the phase diagram of Fig.~\ref{fig:phase} we minimize lattice sums over the shape of each lattice and over the positions of its sublattices. These are the locked lattice; the two species on independent lattices (incommensurate split); a lattice with one vortex of each species per cell and arbitrary displacement; and a crystal with two of each per cell, consisting of alternating rows with independent row registries. We use Nelder--Mead minimization with 8--12 starting points per structure, on a grid of 8 values of $\Lambda/a$ and 9 of $\rho_d/\rho_0$ for each anisotropy.

\section{Derivation of the drag coefficient}
\label{app:drag}

\paragraph{Twisted states}
With twisted boundary conditions the allowed momenta of species $\sigma$ are shifted by $\bm A_\sigma$. In the Nambu basis $(c_{\bm k+\bm A_\sigma},c^\dagger_{-\bm k+\bm A_\sigma})$ the Bogoliubov--de Gennes Hamiltonian is $d_0\openone+d_z\tau_z+{\rm Re}\Delta_\sigma\tau_x-{\rm Im}\Delta_\sigma\tau_y$, with $d_{0,z}=\tfrac12[\xi_\sigma(\bm k+\bm A_\sigma)\mp\xi_\sigma(-\bm k+\bm A_\sigma)]$. Because $\bm v_\sigma(\bm k)$ is odd in $\bm k$, $d_0=\bm A_\sigma\cdot\bm v_\sigma(\bm k)+O(A^3)$ and $d_z=\xi_\sigma+O(A^2)$. To linear order, therefore, only the quasiparticle energies are Doppler shifted. Eigenvectors, coherence factors and the gap are unchanged; a linear change of the gap would have to be even in the relative momentum, which Fermi statistics forbids. The mean-field ground-state energy is $E_{{\rm gs},\sigma}=\tfrac12\sum_{\bm k}[\xi_\sigma(\bm k+\bm A_\sigma)+E_-(\bm k)]$, where the first term comes from normal ordering. The Doppler term in $E_-$ is odd in $\bm k$ and drops out. Expanding to second order gives $N^{-1}\partial^2E_{{\rm gs},\sigma}/\partial A_x^2=N^{-1}\sum_{\bm k}n_\sigma(\bm k)\,\partial^2_{k_x}\xi_\sigma$, with $n_\sigma=\tfrac12(1-\xi_\sigma/E_{\bm k\sigma})$. Since $\bm v^s_\sigma=2\bm A_\sigma$, this equals $4\rho^{xx}_\sigma$, which yields Eq.~(\ref{eq:rhomicro}). At the parameters of Fig.~\ref{fig:fs}(a) we find $4\rho_\up^{xx}=0.261\,t$ and $4\rho_\dn^{xx}=0.155\,t$, hence the value $\rhoeta/\rho_0=0.25$ quoted in Sec.~\ref{sec:London}.

\paragraph{Second-order free energy}
The mean-field contribution is separable in the two species, and the Hartree term is even in each twist, so neither contributes to $\rho_d$. Gap renormalization does not contribute at this order because the mean-field free energy is stationary. Because the two species are statistically independent in the mean-field state, the connected four-point function factorizes exactly. Using the Lehmann identity $\chi(\bm q,i\nu)=\chi(-\bm q,-i\nu)$ we obtain
\begin{equation}
\frac{F^{(2)}}{N}=-\frac{1}{2N}\sum_{\bm q}V(\bm q)^2\,T\sum_\nu\chi_\up(\bm q,i\nu)\chi_\dn(\bm q,i\nu),
\end{equation}
with the density response of each species at $T=0$,
\begin{equation}
\chi_\sigma=\frac{1}{2N}\sum_{\bm k}C_\sigma\Big[\frac{1}{\bar E_\sigma+\delta_\sigma-i\nu}+\frac{1}{\bar E_\sigma-\delta_\sigma+i\nu}\Big],
\end{equation}
where $\delta_\sigma=\bm A_\sigma\cdot\bm w_\sigma$ and
\begin{equation}
C_\sigma=\tfrac12\Big[1-\frac{\xi_\sigma\xi'_\sigma-{\rm Re}\,\Delta_\sigma\Delta_\sigma'^{\,*}}{E_\sigma E'_\sigma}\Big],
\end{equation}
with $E_\sigma\equiv E_{\bm k\sigma}$ and primes denoting momentum $\bm k+\bm q$.

\paragraph{Closed form}
Differentiating with respect to each twist gives 
\begin{equation}
{\partial \chi_\sigma\over\partial A_{\sigma x}}=-\frac{2i}{N}\sum_{\bm k}C_\sigma w_\sigma^x\,\frac{\bar E_\sigma\nu}{(\bar E_\sigma^2+\nu^2)^2},
\end{equation}
which is real and  odd in both $\nu$ and $\bm q$. The frequency integral then follows from
\begin{equation}
\int_0^\infty\frac{\nu^2\,d\nu}{(\nu^2+E_1^2)^2(\nu^2+E_2^2)^2}=\frac{\pi}{4E_1E_2(E_1+E_2)^3},
\end{equation}
which gives $N^{-1}\partial^2F^{(2)}/\partial A_{\up x}\partial A_{\dn x}=4\rho_d$ and hence Eq.~(\ref{eq:rhod}).

\paragraph{Numerical evaluation}
For numerics we decouple the energy denominator using $X^{-3}=\tfrac12\int_0^\infty s^2e^{-sX}ds$. This factorizes the $\bm k$ and $\bm p$ sums into products of cross-correlations of functions of $\bm k$ and $\bm k+\bm q$, each evaluated by fast Fourier transform. The cost per $s$ is then $O(N\ln N)$; we use 160 logarithmically spaced values of $s$. We checked the result against direct finite-difference differentiation of the full twisted response, which agrees to all quoted digits ($4\rho_d=2.483\times10^{-4}U^2/t$ at $N=24^2$, $\Delta=0.3t$). Results are converged in $N$ to better than $10^{-3}$ relative accuracy at every $\Delta$. They satisfy $\rho_d^{xx}=\rho_d^{yy}$ and $\rho_d^{xy}=0$, and they are identical for the helical and chiral states, since Eq.~(\ref{eq:rhod}) depends on $c_\sigma$ only through $c_\sigma^2$.

\bibliographystyle{apsrev4-2}
\bibliography{vortex_refs}

\end{document}